\def\arxivcopy{}

\documentclass[10pt,letterpaper]{article}
\usepackage[top=0.85in,left=2.75in,footskip=0.75in]{geometry}

\usepackage{amsmath,amssymb}

\usepackage{changepage}

\usepackage{textcomp,marvosym}

\usepackage{cite}

\usepackage{nameref,hyperref}

\usepackage[right]{lineno}

\usepackage[nopatch=eqnum]{microtype}
\DisableLigatures[f]{encoding = *, family = * }

\usepackage[table]{xcolor}

\usepackage{array}

\newcolumntype{+}{!{\vrule width 2pt}}

\newlength\savedwidth

\newcommand\thickhline{\noalign{\global\savedwidth\arrayrulewidth\global\arrayrulewidth 2pt}%
\hline
\noalign{\global\arrayrulewidth\savedwidth}}

\raggedright
\usepackage[aboveskip=1pt,labelfont=bf,labelsep=period,justification=raggedright,singlelinecheck=off]{caption}

\makeatletter
\renewcommand{\@biblabel}[1]{\quad#1.}
\makeatother

\usepackage{lastpage,fancyhdr,graphicx}
\usepackage{epstopdf}
\fancyheadoffset[L]{2.25in}
\fancyfootoffset[L]{2.25in}
\ifdefined\arxivcopy \def\readingcopy{}\fi

\ifdefined\readingcopy
  \fancyheadoffset[L]{0pt}
  \fancyfootoffset[L]{0pt}
  \newcommand{\figfile}[1]{\begin{center}%
    \includegraphics[width=0.96\linewidth]{figures/#1}\end{center}}
  \ifdefined\arxivcopy\else
    \IfFileExists{build_stamp.tex}{\input{build_stamp}}{\def\buildstamp{uncommitted build}}
  \fi
\else
  \newcommand{\figfile}[1]{}
\fi

\begin{document}

\vspace*{0.2in}

\begin{flushleft}
{\Large
\textbf\newline{Allosteric pathways revisited: conduction without a dominant path}
}
\newline
\\
Nobuyuki Ota\textsuperscript{1*}
\\
\bigskip
\textbf{1} Independent Researcher, Burlingame, California, United States of America
\\
\bigskip

* nobuyuki.ohta@gmail.com
\end{flushleft}

\section*{Abstract}
How an allosteric perturbation propagates between distant sites, how that propagation
relates to function, and whether a single pathway dominates remain unsettled.

We revisit anisotropic thermal diffusion (ATD), a non-equilibrium molecular dynamics
method that follows kinetic energy redistribution after heating one residue. We build
residue networks from force-field interaction energies, structural contacts, and
substitution responses of the protein language model ESM Cambrian reading sequence alone.
The graph Laplacian describes transient diffusion and, under specified source and sink
conditions, stationary flow.

In PSD95-PDZ3, these networks largely reproduce the arrival order reported by ATD. Across
the constructions examined, this five-residue readout depends mainly on connectivity
rather than on precise interaction strengths. On the contact and substitution-response networks,
stationary flow is distributed: every non-negative decomposition assigns less than $32\%$
of it to any single route, for all five sinks.

We compare stationary potentials with coupling free energies from double-mutant cycles in
sets of ten and twelve residues. With the buried histidine heated in ATD as the source,
the positive correlation between the language-model network potential and
histidine--residue couplings reverses after controlling for spatial distance. With
ligand-contacting residues as the source, a moderate correlation with ligand--residue
couplings remains after distance control. For the distal-helix source, on the contact
network, neither the stationary potential nor the node current adds detectable
explanatory power to deep mutational scanning across $46$ residues after controlling
for four structural covariates. These comparisons also differ in networks, readouts and
measurements, and do not isolate the effect of the source.

Reproducing perturbation propagation does not establish a functional allosteric pathway. A
fixed network describes how a perturbation spreads, not the associated structural changes
or redistribution among conformational states, nor their effects on binding and activity.
Connecting propagation to these responses is essential for a predictive understanding of
allostery.

\section*{Author summary}
Proteins are machines in which a molecule binding at one site can change activity far
away. We can now predict a protein's shape from its sequence, but explaining action at a
distance remains difficult. Twenty years ago we proposed a way to study it: cool the
protein, heat one amino acid, and watch where the energy goes. We ask whether that
arrival order can be recovered without molecular dynamics simulations, from networks
built from structure or from a protein language model. Even the sequence-derived network
reproduces much of it. It also tells us something we did not expect: the order depends
more on which amino acids are connected than on how strongly they interact, and the flow
spreads across many routes, with none dominating in our analysis. Agreement with
published measurements on this protein varied across perturbation settings. We do not
conclude that there is no pathway, only that tracing where a perturbation spreads does
not by itself reveal how the protein regulates function. A protein may change its
function by changing shape, or by shifting the balance among them; a fixed network alone
cannot describe those changes, and capturing them is the next step.

\ifdefined\arxivcopy\else\linenumbers\fi

\section*{Introduction}
Allostery allows a perturbation at one site of a protein to alter its function at a distant site,
and is central to biological regulation. A ligand or binding partner can act at a remote site
through energetic or conformational coupling, which may involve a change in structure, in dynamics,
or in the balance among conformations, sometimes without a large change in the average structure.
How a perturbation propagates through a protein and how it changes function are distinct
questions, and a description of the first does not by itself account for the second.

Haemoglobin binds oxygen cooperatively through interactions between its
subunits~\cite{Perutz_1970}, while molecules bound at distant sites modulate its oxygen
affinity~\cite{Arnone_1972}. In G-protein-coupled receptors, agonist binding on the extracellular
side promotes conformational changes that enable G-protein activation on the cytoplasmic
side~\cite{Rasmussen_2011}. Binding of thrombomodulin to thrombin alters its substrate
specificity, suppressing fibrinogen cleavage~\cite{Esmon_1982} while promoting protein C
activation~\cite{Esmon_1981}.

These examples illustrate the diversity of allosteric regulation, but they also pose a common
question: can the propagation of a local perturbation through a protein account for its effect on
function at a distant site?

Several complementary approaches have been used to investigate allosteric communication, each
estimating a different quantity. Covariation across a protein family identifies positions that
appear statistically coupled, and applied to PDZ domains it produced a chain-like network linking
the specificity residue to distant sites~\cite{Lockless_1999}; the analysis requires a family deep
enough to support the statistics, and a statistical coupling does not by itself say whether the
positions matter for specificity, for stability, for folding or for transmission. Double-mutant
cycles quantify thermodynamic coupling between two selected perturbations through the
nonadditivity of their effects on binding free energy, for pairs chosen in
advance~\cite{Chi_2008,Laursen_2020}. Nuclear magnetic resonance reports structure, dynamics and
exchange, and in a PDZ domain it has been used to map networks of energetic and dynamic coupling in
side-chain motion~\cite{Fuentes_2006}. Molecular dynamics follows the atomic motion itself and can
resolve conformational change and correlated dynamics, although resolving the relevant transitions
and the long-range coupling may require extensive sampling~\cite{Dorbath_2026}. None of these
quantities, on its own, establishes that an observed coupling or propagation pattern corresponds
to a functional allosteric pathway. A central question is therefore whether allosteric
communication follows a dominant pathway through the protein or is distributed across many routes,
and whether either description of propagation can account for functional coupling.

Anisotropic thermal diffusion (ATD) was developed to infer possible intramolecular communication
routes from the propagation of locally deposited energy. In this approach a protein is equilibrated
at low temperature, a selected side chain is heated, and the redistribution of kinetic energy is
followed through the surrounding residues~\cite{Ota_2005}. Unlike equilibrium correlation
analyses, ATD probes the response to a localised perturbation directly, without the extensive
sampling needed to resolve correlations at equilibrium; and unlike covariation analysis it applies
to a single protein, with no alignment of homologues. What it follows is the redistribution of
kinetic energy, not a coupling free energy, so the order in which residues respond is a property
of transport and not a measurement of functional coupling. When ATD was applied to the third PDZ domain of PSD-95,
energy deposited at His372 reached Ile327 and Phe325 before Ile341, Ala347 and Leu353. The inferred route
overlapped residues identified by statistical coupling analysis~\cite{Lockless_1999}, although the
functional interpretation of such networks has been
challenged~\cite{Fodor_2004,Chi_2008}.

Subsequent work has complicated the picture. Different methods have identified different networks
in PDZ domains, collectively implicating a large fraction of the
domain~\cite{Gautier_2018}; whether that reflects limitations of the methods or a property of the
domain is unresolved. Perturbation response scanning, which treats the domain as an elastic
network and reads its linear response, has identified putative communication pathways in this
same domain and finds that removing the distal $\alpha$3 helix alters
them~\cite{Gerek_2011}. Nonequilibrium simulations of this domain describe the response as a
cooperative rearrangement of clusters of contacts, with several competing mechanical pathways
rather than one~\cite{Ali_2022,Dorbath_2026}. These findings raise a question the original
analysis could not resolve: which features of an inferred communication network reflect the
protein, and which arise from the method used to construct it? Three developments now make that
question more accessible: residue-level experimental measurements of functional
coupling~\cite{McLaughlin_Jr_2012,Faure_2022}, quantitative network methods for analysing
distributed transport, and sequence-based models that supply residue relationships without
molecular dynamics or an experimentally determined structure. Separating what belongs to the protein from what belongs
to the method takes more than new ingredients, however: the representations have to be placed in a single framework, so that the
same readout can be computed on each, deliberately degraded controls can be scored alongside them,
and the outcome can be held against experiment.

Protein language models have learned representations of protein sequences that capture aspects of
residue contacts and of the constraints that shape a fold~\cite{Rives_2021}. A predicted structure makes it possible
to construct a residue contact network for almost any protein, but does not by itself establish
how a perturbation propagates through it. Residue--residue relationships can also be estimated
from such a model directly, by measuring how its predictions respond to amino acid substitutions.
Unlike a contact map, which records spatial proximity, the resulting sequence-derived matrix is a
candidate representation of relationships learned from sequence, and it is not a measurement of
interaction energy. Whether these relationships carry information about propagation beyond what a
structural contact network already provides remains to be tested, and is examined here at the last
step of the construction described below.

Applications of protein language models to allostery have largely focused on classifying
pockets or residues as allosteric, motivated by the value of such sites as drug
targets~\cite{Nussinov_2013}. Accuracy remains lowest for the sites furthest from the
orthosteric pocket~\cite{Gatlin_2026}. Attention between a residue and a functional site has also been used as a
direct score~\cite{Kannan_2026}, but a score of that form does not account for propagation
through intermediate residues. Locating the residues involved and describing how a perturbation
spreads among them are different problems, and the second motivates treating the inferred
relationships as a network on which transport is computed.

Here, inspired by ATD, we develop a graph formulation of propagation, in which residue
interactions define the weights of a graph and the graph Laplacian supplies two complementary
descriptions of transport: the matrix exponential, which gives the spreading of a localised
perturbation in dimensionless time, and the pseudoinverse, which gives the stationary response to
a perturbation held between a source and a sink and, through Ohm's law, the flow along every
contact. A score that reads a single step on the same graph is recovered as the initial rate of
the first: the weight of the edge from the source to a residue sets how fast the perturbation
reaches it at short times. Such scores and transport calculations are therefore points on one
continuum rather than competing constructions. The
quantities that follow --- the current through each residue, the effective resistance between two
sites, and a decomposition of the flow into routes ---
are defined properties of a weighted graph, and what they mean physically depends on what the
weights represent. Derivations are given in \nameref{S1_Appendix}.

Because the formulation is independent of how the weights are obtained, we construct residue
networks from force-field interaction energies, from structural contacts, and from residue
relationships inferred from a protein language model. None of the three requires a molecular
dynamics trajectory, and they remove in turn the need for a physical force field and for an
experimentally determined structure. The perturbation site is likewise an argument rather than a part of the model. This
allows us to use His372 as the source, as in the original ATD simulations, and to compare the
resulting propagation with the order reported there. The same framework can then be applied to the
ligand-binding site and to the distal $\alpha$3 helix, where its predictions are evaluated instead
against experimental measurements of energetic coupling.

In PSD95-PDZ3 the propagation order reported in the original ATD study remains largely preserved
across these representations. For this five-residue readout, and across the network constructions
examined here, the arrival order depends more on which residues are connected than on the
magnitudes of their interaction weights. The resulting stationary flow is distributed over a
conducting region rather than concentrated along a single dominant pathway.

How closely the calculated readouts track the published measurements differs across
the three sites at which this domain has been perturbed. With the ligand-contacting surface as the
source, the correlation with measured coupling free energies holds up under control for distance,
alone or together with packing or burial. With the buried histidine the original simulation
heated, the positive correlation reverses once distance is controlled for. On the distal helix the contact
network leaves no contribution that the four structural covariates of that axis do not already
account for, while a comparison added after the frozen analyses finds one for the
substitution-response network on one of the two measured terms, in a direction the
construction does not predict and without separating that network from the contact one. These
comparisons are not a controlled exchange of the source: the graphs, the readouts, the
experiments and the covariates differ between them as well, so the differences in agreement
cannot be assigned to the source alone.

A fixed residue network
describes how a perturbation spreads, but the calculations reported here do not model the change
of conformation, or the redistribution over conformations, in which an allosteric effect is
realised, nor the change in binding or activity that accompanies it. Agreement in modelled
transport therefore does not by itself establish a functional allosteric pathway. What can be
scored here is also limited: the domain is small, and the original order is scored on five
residues. Against a deep mutational scan, the language-model conduit score shows no detectable
additional explanatory power once six covariates are controlled, and the same is true of an
established structure-based method and of a coevolutionary model evaluated in that same
six-covariate regression. The framework thus
provides a way to examine how a perturbation at a defined site propagates through a residue
network, while leaving open whether the resulting patterns account for functional allosteric
coupling.

\section*{Results}

\subsection*{Propagation through a residue network}

\begin{figure}[!h]
\figfile{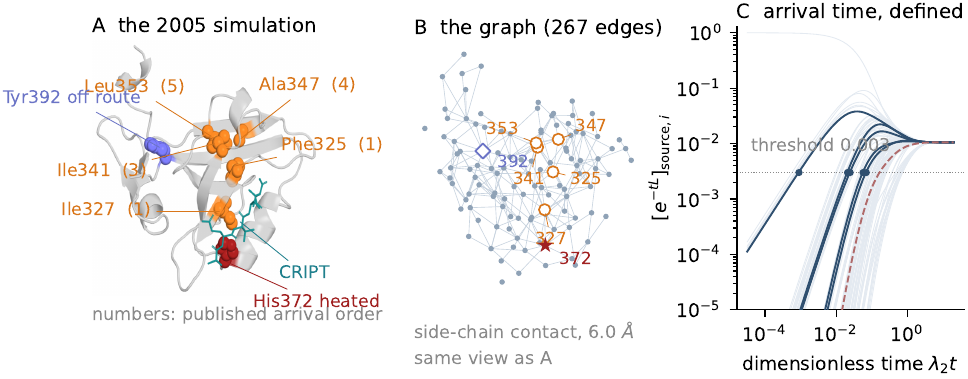}
\caption{{\bf The 2005 simulation, the graph, and the quantity being measured.}
(A) The crystal structure of PSD95-PDZ3 bound to the CRIPT peptide (PDB 1BE9), with the
heated residue His372 and the residues of the published arrival order shown as side
chains and numbered as reported; Tyr392, off the proposed route, is marked for contrast.
The view is set by the published route itself: its principal axis is placed vertically
with the heated residue at the bottom, so that the route lies in the plane of the page as
it does in Fig.~4 of the 2005 paper. The one remaining freedom, rotation about that
vertical axis, was chosen for legibility. Every structural panel in this paper uses the
same camera.
(B) The same residues as a graph, with edges from side-chain heavy-atom contact. Each
residue is drawn at the projection of its side-chain centroid under the same camera as
panel A, so the two panels can be read against one another; the five residues of the
arrival order carry their numbers, and His372 and Tyr392 are marked as in A. The layout
is a projection and carries no structural claim of its own.
(C) $[e^{-tL}]_{\mathrm{source},i}$ against dimensionless time for all residues on the
language-model graph, with the five named residues drawn in full; the arrival time of a residue is where its curve
crosses the threshold. Ala347 and Leu353 cross in the opposite order to the published
one, which is why the rank correlation for this graph is $+0.87$ rather than the $+0.97$
that exact agreement would give.}
\label{fig1}
\end{figure}

PSD95-PDZ3 was modelled as a network of interacting residues, and graph diffusion was used
to follow how a perturbation placed at one site spreads to the rest (Fig~\ref{fig1};
Methods, \nameref{S1_Appendix}). The same network also supports a stationary calculation,
in which a perturbation is supplied continuously at a source and removed elsewhere, and the
resulting flow is distributed over the residues, so that the spread of a transient perturbation and the distribution of
a sustained one can be compared on identical weights. Both are properties of the
constructed network rather than measurements of energy transfer or of functional coupling,
and neither establishes by itself that a residue lies on a functional allosteric pathway.

\begin{figure}[!h]
\figfile{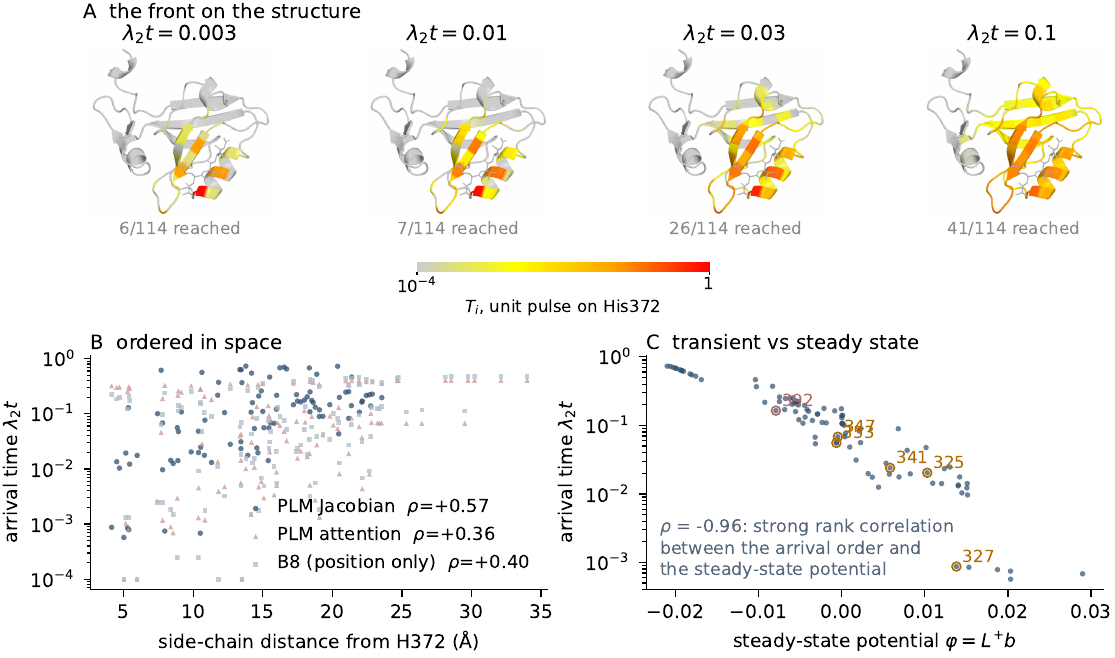}
\caption{{\bf The front in time, from a graph built from substitution responses.}
(A) The heat distribution $T_i(t)$ on the structure at four dimensionless times, from a
unit pulse on His372, with the number of residues past the arrival threshold given below
each. The colour scale is logarithmic and shared. (B) Arrival time against side-chain
distance from the source, for each graph over the non-source residues it reaches: the
language-model graph ($\rho = +0.57$, over the $94$ it reaches), a graph from the same
model's attention ($+0.36$, over all $114$) and a null graph retaining only sequence
separation ($+0.40$, over all $114$). Restricted to the $94$ residues the language-model
graph reaches, the latter two give $+0.21$ and $+0.20$; that subset is defined by the reach
of the language-model graph and excludes the more distant residues. (C) Arrival time against the stationary potential
$\phi$, for the same source and a uniform sink: under these conditions the two are not
independent ($\rho = -0.96$ over the same $94$ residues).}
\label{fig2}
\end{figure}

In the network inferred from the protein language model's substitution responses,
arrival time correlated with
three-dimensional distance from the source at $\rho = +0.57$ over the $94$ residues that
reached the threshold (Fig~\ref{fig2}). The corresponding correlations were $+0.36$ for a
network built from the same model's attention and $+0.40$ for a null network retaining
only sequence separation, both of which reached all $114$ non-source residues. Restricting
the comparison to the same $94$ residues gave $+0.21$ and $+0.20$ respectively, although
that subset is defined by the reach of the sequence-derived network itself and excludes the
more distant residues, whose side-chain distance from the source has a median of
$24.7$~\AA{} against $14.7$~\AA{} inside it. The substitution-response network gave the
strongest correlation under both comparisons, so that result does not follow from the
residue sets differing. Not
reaching the threshold is a statement about the threshold and not about whether a
perturbation arrives at all, and the reach itself differs between the graphs, so the two
properties are reported separately. Arrival time is also
strongly correlated with the stationary potential, at $\rho = -0.96$ over those same $94$
residues, on this graph with His372 as the source and a uniform sink, so under these
conditions the two calculations largely return the same ordering of
residues. The time evolution is therefore used to obtain the arrival order the comparison
with ATD requires, and that order is largely consistent with the ranking by stationary
potential. The two calculations are not
thereby equivalent: the transient also gives when each residue is reached relative to the
others, and the stationary solution gives a current on every edge, which an ordering does
not contain.

\subsection*{What survives when the ingredients are removed}

The original ATD calculation used three ingredients that the amino acid sequence does not
supply: an experimentally determined structure, a physical force field, and a molecular
dynamics trajectory. The graph
formulation requires none of them in principle, because the readouts act on whatever
weights are supplied. This makes it possible to construct a series of
networks requiring progressively less input information and ask, at each step, whether the
propagation that ATD reported in 2005 is still obtained. We refer to the four resulting constructions as rungs:
rung~0 is the original simulation; rung~1 replaces the trajectory with interaction
energies computed on the same structure with a molecular mechanics force field; rung~2
replaces those energies with the binary fact of side-chain contact; rung~3 replaces the
structure with substitution-response scores read from a protein language model. Although the molecular
dynamics trajectory is removed at rung~1, all three graph rungs retain a time evolution
through the heat kernel, which is analytic.

The readout is fixed before the comparison and is the same at the three graph rungs: the order in
which residues are reached by the front. Rung~0 is not computed here; it supplies the
reference order
Ile327, Phe325 $\rightarrow$ Ile341 $\rightarrow$ Ala347 $\rightarrow$ Leu353 reported for
heating His372~\cite{Ota_2005}; agreement is scored as a Spearman rank correlation. The reported
order contains one tie, since Ile327 and Phe325 were reported as arriving together, and
the calculation assigns them distinct times; the correlation therefore attains a maximum
of $+0.97$ rather than $+1.00$ when the order is reproduced exactly, and the six values
immediately below it are $+0.87$, reached by transposing either of the two lowest adjacent
pairs, then $+0.82$ for transposing the pair above them, and $+0.72$, $+0.67$, $+0.62$ and
$+0.56$. The readout is thus a discrete scale --- the $120$ possible
orderings give thirty distinct values --- and not a continuous one, and
$+0.97$ in what follows means exact agreement with the published order.

Two conditions have to be held constant for the three graph rungs to be comparable, and were not in our own
earlier calculations: residue pairs within two positions in sequence are excluded at each of
them, because the frozen language-model configuration excludes them and rungs~1 and~2 must
be brought to that condition rather than the reverse; and the number of edges is matched to
the edge count of the contact graph under the same exclusion, so that a rung cannot win by
being denser. Neither condition applies to rung~0, which is a molecular dynamics trajectory
with no edges to exclude or count.

\subsubsection*{The ladder}

\begin{figure}[!h]
\figfile{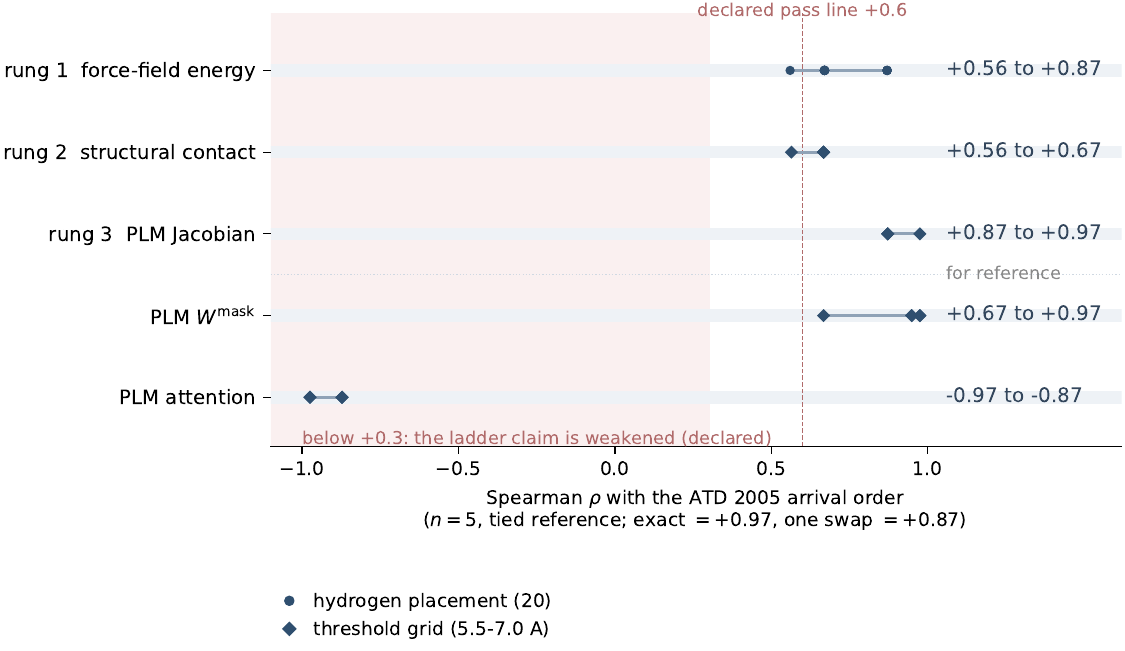}
\caption{{\bf The ladder.} Spearman correlation with the published arrival order at each
rung. Circles mark the spread over repeated hydrogen
placement, over the twenty preparations reported in the text, and diamonds mark the spread
over the contact-threshold grid. The two spreads reflect different sources of variation and
should not be compared as measures of stability. The declared pass line at $+0.6$ is shown,
as is the region below $+0.3$ at which the ladder claim was declared to be weakened.}
\label{fig3}
\end{figure}

The arrival order reported by ATD is largely retained as the information required to
construct the networks is reduced (Fig~\ref{fig3}, Table~\ref{table2}). Rung~1 gives
$+0.56$ to $+0.87$, rung~2 gives $+0.56$ to $+0.67$, and rung~3 --- a graph whose weights are
inferred from one sequence, with no structure, no force field and no trajectory --- gives
$+0.87$ at four
points of the contact-threshold grid and $+0.97$ at the fifth. Two lines were declared before the comparison was run: the ladder holds if all three
graph rungs reach $+0.6$, and the claim is to be weakened if any of them falls below
$+0.3$. None of the three falls that far. The pass line itself is not cleared everywhere:
rung~2 reaches $+0.56$ at one point of the contact-threshold grid, while rung~1 meets the
$+0.6$ criterion in $19$ of $20$ preparations at the adopted condition, with the remaining
preparation giving $+0.56$. The two shortfalls
are therefore of different kinds, and the statement that every graph rung clears $+0.6$ holds
for the adopted threshold and for the preparation reported, not for every point of the grid
or every preparation.

The two spreads in Fig~\ref{fig3} are of different kinds and are drawn with different
symbols for that reason. The rung~1 interval is the spread over repeated preparations of
the same structure: hydrogen placement is not deterministic. In a separate set of five
preparations the absolute pairwise interaction energies before density matching agree with
those of the first at rank correlation $+0.975$ to $+0.987$. Across twenty preparations,
however, agreement with the published arrival order ranges from $+0.56$ to $+0.87$. The size of this variation reflects the coarseness of a rank
correlation on five residues. Ile327 is reached more than two orders of magnitude earlier than Phe325 in every
preparation, and Phe325 precedes the remaining three residues in all twenty. All variation
in the arrival order is therefore confined to Ile341, Ala347 and Leu353, whose
latest-to-earliest arrival-time ratio ranges from $1.26$ to $2.58$. The three orderings of
that triple that occur are $+0.87$, $+0.67$ and $+0.56$, each one adjacent transposition
from the next. The rung~2 and rung~3
intervals are instead the spread over the contact-threshold grid, which changes the edge
count that all rungs are matched to. Given the small number of
residues and the variation within each rung, we do not interpret these differences as
evidence that one rung performs better than another. The main result of the ladder is that
much of the reported arrival order is retained even when the network weights are inferred
from sequence alone.

Two rows are shown for reference rather than as rungs. The mask-based language-model
weights give correlations from $+0.67$ to $+0.97$ across the grid, with no monotonic trend
as the contact threshold changes. Attention gives
$-0.87$ to $-0.97$ at every point, reproducing the
published order in reverse --- at most points of the grid the same value, to two decimal
places, as a graph built from sequence separation alone, which is the first of several
readouts on which the two coincide.

\subsubsection*{Arrival order is more sensitive to network topology than to edge weights}

That a graph whose residue-pair scores are inferred from sequence alone reproduces a
propagation order obtained from
molecular dynamics invites the obvious deflationary explanations, and they can be tested
directly by destroying one property of the graph at a time while keeping the rest
(\nameref{S1_Appendix}). The two manipulations that matter are symmetric. Shuffling the
edge weights while keeping the edges (B2a) largely retains the agreement: the mean over
200 draws is $+0.84 \pm 0.08$ against an observed $+0.87$, with individual correlations
ranging from $+0.72$ to $+0.97$. The draws take four values, and $23$ of the $200$ take one
that no single transposition of the observed order can produce. Several orders give the
same correlation, and the stored draws record the correlations rather than the orders, so
the draws are counted by value and not by ordering. Rewiring the edges while keeping the
weights (B2b) reduces the mean agreement to near zero. The rewiring is a sequence
of double-edge swaps, $(i,j),(k,l) \rightarrow (i,l),(k,j)$, which preserves the number of
contacts made by every residue, the total number of edges and the multiset of weights, and
changes only which pairs are joined; swaps are restricted to the pairs the real graph is
permitted to have, so that the null cannot acquire the sequence-adjacent edges the
exclusion removes. On the language-model graph the correlation falls from $+0.87$ to
$-0.05 \pm 0.47$ over 200 draws at the adopted threshold, a one-sided $p$ of $0.025$. A
separate sensitivity analysis over the threshold grid gives means between $-0.13$ and
$+0.01$, with $p$ from $0.010$ to $0.070$. The rewired graphs are no less connected than the original --- at $5.5$~\AA{}, $13.1$
components against $14$, with the source in a component of $103$ residues rather than $94$, and an
order computable in every one of the 200 draws at every threshold --- so what has been
removed is the topology and not the ability to conduct. What it does not preserve is the weighted degree: the weights travel
with the edges they sit on, so the total weight at a residue moves even though its number
of contacts does not. The other manipulation bears on
that gap rather than closing it: shuffling the weights disturbs the weighted degree as
well and leaves the order largely intact, so the weighted degree on its own does not
account for the loss under rewiring. The two manipulations disturb it in different ways
and by different amounts, so this constrains that explanation rather than excluding it.

A third null, which keeps only the number of
edges and randomises which pairs they join (B2c), gives $-0.04 \pm 0.50$ and does not
remove more than the rewiring does. It is reported for completeness and not as a separate
test: fixing the edge count alone leaves the degrees, the connectivity and the diffusion
free to move together, so a loss under it cannot be assigned to any one of them, and at a
one-sided $p$ of $0.047$, against $0.025$ for the rewiring, it separates the observed value
less sharply than the rewiring that holds the number of edges at each residue fixed. It
also fragments the graph often enough that the arrival order could not be computed in one
of its $200$ draws, and that in ten further draws the front reached fewer than all five
reference residues, so those are excluded as well; the rewiring null is measurable on all
five residues in every draw.

Replacing the graph with one that depends on sequence separation alone (B8) gives $-0.97$,
the published order reversed. This null fixes none of the properties the other two
hold constant --- every weight becomes the average over pairs at the same separation, so
the edge set, the degrees and the connectivity all change together --- and what it can
support is correspondingly one-sided. Position along the chain, in the form of a graph
built from separation alone, is not sufficient to produce the order; nothing follows from
it about what is. Where this null appears again it is as a baseline for
another quantity, and not as a test of what the order requires.

\begin{figure}[!h]
\figfile{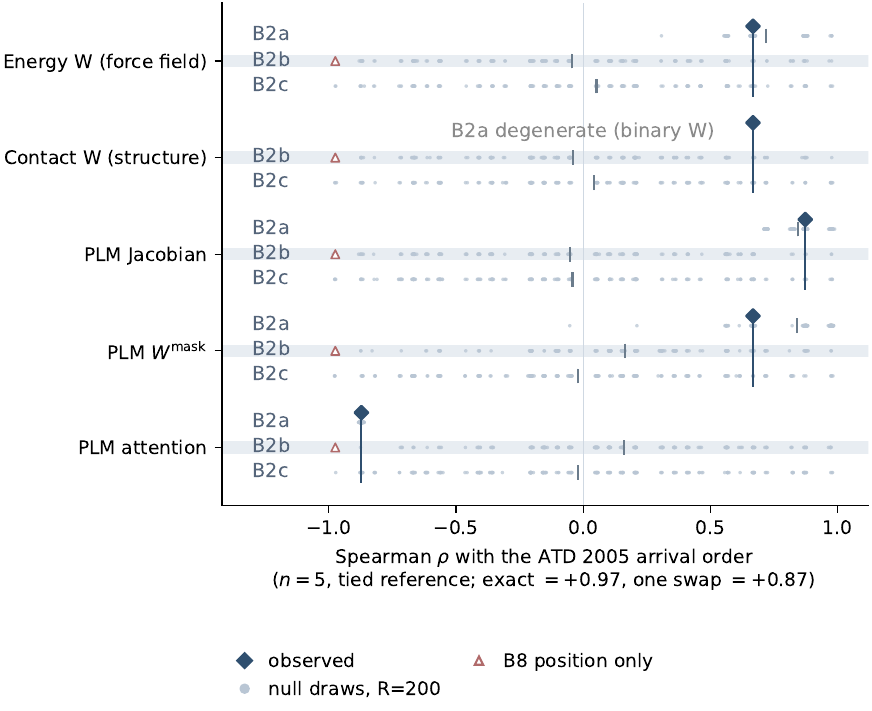}
\caption{{\bf Null distributions for every graph.} Observed correlation (vertical line
and diamond) against three nulls sampled 200 times each, of which only the draws reaching
all five reference residues are retained ($189$ to $200$ depending on the null and graph): weights shuffled with the edges kept
(B2a), edges rewired by double-edge swaps with every degree kept (B2b), and only the
number of edges kept (B2c), with the position-only null (B8) as a single point. No graph
exceeds its own weight-shuffled null. Both rewiring nulls are centred near zero but
broad, so the graphs that reproduce the published order sit in their upper tails without
being sharply separated from them, and the attention graph, which reproduces its reverse,
sits in the lower tail. B2a and B2b each hold more fixed than B2c, which fixes the edge count alone and
is shown for completeness; none of the three holds the weighted degree fixed. Weight shuffling is degenerate for the binary contact graph, which therefore
has only the rewiring nulls.}
\label{fig4}
\end{figure}

Taken together, these results suggest that the five-residue arrival order is more
sensitive to the pattern of connections than to the precise assignment of edge weights.
Shuffling the weights largely retains agreement with the published order, whereas rewiring
the connections substantially reduces the mean correlation, even when the degree of every
residue is preserved. The graph built from sequence separation alone also fails to
reproduce that order. This conclusion is specific to the arrival-order readout examined
here. Edge weights remain important in determining the time evolution of the diffusion,
the stationary currents and the amplitude of each residue's response, all of which are
used in the comparisons that follow. The null distributions make this quantitative (Fig~\ref{fig4}): the
observed value of $+0.87$ for the language-model graph lies within the weight-shuffled
distribution, $+0.84 \pm 0.08$, with a one-sided $p$ of $0.64$, and the same holds at every
point of the threshold grid, where a separate sensitivity analysis gives $p$ between $0.52$
and $0.86$. The force-field graph is not deterministic to prepare, because hydrogen
placement is not, and the network used here was frozen after preparation so that the
figures and the values reported do not move when they are regenerated. In that
preparation the observed value of $+0.67$ lies within its own shuffled distribution,
$+0.72 \pm 0.12$, with a one-sided $p$ of $0.85$. Across the five preparations on record
the one-sided $p$ ranged from $0.39$ to $0.95$, and in none of them was the observed
correlation higher than the shuffled values by more than chance. These $p$-values are
empirical and the statistic is discrete, so they cannot be reconstructed from the mean
and standard deviation: a large fraction of the draws fall exactly on the observed value
rather than below it, and the convention for counting ties is stated in the Methods. The binary contact graph
cannot be tested this way at all, since shuffling identical weights is the identity, which
is why the weight side of the comparison requires a continuous-valued graph to be
meaningful.

The rewiring null is the sharper of the two, and it is also where the limits of a
five-residue readout show. Its spread is wide --- a standard deviation near $0.45$ --- so
an observed value in its upper tail identifies which manipulation removes the signal
rather than establishing a sharp separation. On the language-model graph it is below
$0.05$ at four of the five thresholds. Those five thresholds are a
sensitivity analysis on one protein and one reference order, not five independent
experiments. On the binary contact graph, where it is the only one of the pair that can
be applied at all, the mean falls from $+0.67$ to $-0.09$ at the adopted threshold, with
the one-sided $p$ between $0.060$ and $0.159$ across the grid, so the structural graph is
not separated from its own rewired null by this readout. These figures are from the
threshold-grid draws, which are a separate set from those behind Fig~\ref{fig4}; on the
latter the same manipulation gives $-0.04$ at the adopted threshold, at a one-sided $p$ of
$0.095$. The force-field graph behaves the same way: its rewired
null has a mean of $-0.04$ against an observed $+0.67$, at a one-sided $p$ of $0.10$ at
the adopted threshold, which is the only threshold at which it was computed. Among the
three graph rungs, therefore, only the substitution-response graph separates from its
rewired null at the nominal $0.05$ level at the adopted threshold; on the others the manipulation moves the mean by a comparable amount without
separating the observed value from the null, which the width of the null and the five
residues of the readout are sufficient to explain. The mask-derived graph is not consistent across the grid,
with $p$ between $0.005$ and $0.21$, and is not used in the claim. For the
attention graph the rewired null is better than the graph itself at every threshold,
$+0.13$ to $+0.21$ against an observed $-0.87$, which is the same verdict reached from
the position-only comparison.

The weight-shuffling test has an obvious objection: a decaying function of distance is a
poor guess at the strength of an interaction, and a null that shuffles poor weights proves
little. We therefore repeated it with physically motivated interaction-energy weights
(Table~\ref{table3}).
Interaction energies computed with a molecular mechanics force field are physically
motivated and unevenly distributed. Under the exclusion and the matched density used for
the graph rungs, the interquartile ratio across contact edges is $2.4$ to $3.7$ over the
threshold grid and the largest edge exceeds the median by a factor of $5.2$ to $6.1$, while
$20\%$ to $30\%$ of the retained edges lie between residues that are not in contact at all,
at a median separation of $18$ to $38$ residues in sequence. There was room for the weights
to matter. They did not: the force-field graph behaves like the others under
shuffling, with the observed value inside the shuffled distribution for the total energy
and for the van der Waals term alone, in every preparation we ran. Changing the protonation state of the heated histidine provides a third, and
sharper, version of the same test, because it alters the weights at the source itself: the
median electrostatic edge of His372 rises by a factor of $8.4$ and the rank order of its
$110$ electrostatic edges is disturbed to $\rho = +0.74$. Despite these changes in the
electrostatic interactions at His372, all three protonation states give the same arrival
order and a correlation of $+0.87$ with the published order.

One observation from the force-field rung is worth separating out, because it concerns
which part of an interaction does the work. The three terms were compared on one stored
preparation, over the threshold grid and the three protonation states of His372, giving
fifteen conditions each. In that preparation the van der Waals term taken alone gives
$+0.87$ in all fifteen; the total gives $+0.87$ in eleven and $+0.67$ in four; the
electrostatic term gives $+0.21$ in eleven and $-0.05$ in one. In the remaining three,
which are the narrowest threshold in each of the three protonation states, Ala347 lies
outside the component containing the source and is never reached, so no five-residue
correlation is assigned to them. The figures are read from stored matrices because
hydrogen placement is not deterministic; storing them makes the comparison reproducible but
does not make it independent of how the hydrogens were placed. An earlier preparation from the same
crystal structure gave the van der Waals term $+0.87$ in thirteen of the fifteen conditions
rather than all of them, so its constancy belongs to the stored preparation and not to the
term. Taking the two preparations together, the van der Waals term and the total
both run from $+0.67$ to $+0.87$ and the electrostatic term from $-0.05$ to $+0.21$; the
separation between the electrostatic term and the other two is what survives. What the comparison establishes is which term,
once its weights are reduced to the edge count of the contact graph, reproduces the
arrival order; whether van der Waals interactions carry energy transport in the protein is
a separate question that these graphs do not address. Separately, an
electrostatic graph with no distance-dependent screening produces no front that the
arrival threshold can resolve, fewer than three of the five named residues crossing it.
The reason lies in the matching of density rather than in the spreading itself. Before
density matching the unscreened electrostatic graph is connected and retains every
admissible residue pair, $6328$ of the $6555$ pairs in the domain. Reducing it to the edge count
of the contact graph, $230$ to $369$ edges across the grid, keeps only its strongest
entries: charge--charge pairs separated by a median of $13.5$ to $17.0$~\AA{} and not in
contact in about $94\%$ of cases. The heated histidine is neutral at pH 7, and its largest
electrostatic edge, between $24.4$ and $27.7$ in these units, falls below the weakest edge
that survives, which runs from $41.5$ to $62.2$. At every threshold it is therefore left
with no edges at all, reaching only itself, so the perturbation never leaves the source.
Before the density is matched the same matrix is connected, every residue crosses the
threshold, and the arrival times, taken over the residues other than the source itself,
span two orders of magnitude. The failure is therefore a property of the representation
imposed on the matrix and not of long-range electrostatics as such. The component of the interaction
that behaves like contact is the component that reproduces the published order on these
graphs; whether it is also the component that carries energy in the protein is not
something this calculation can decide. This is consistent with, rather than additional
to, the conclusion above.

\begin{table}[!ht]
\centering
\caption{{\bf The ladder, with the graph rungs brought to the same conditions.}}
\begin{tabular}{|l|l|l|l|}
\hline
\textbf{Rung} & \textbf{Weights from} & \textbf{$\rho$ with ATD order} & \textbf{Source of spread} \\ \thickhline
0 & non-equilibrium MD & reference order~\cite{Ota_2005} & --- \\ \hline
1 & force-field interaction energy & $+0.56$ to $+0.87$ & hydrogen placement \\ \hline
2 & side-chain contact & $+0.56$ to $+0.67$ & contact threshold \\ \hline
3 & language-model Jacobian & $+0.87$ to $+0.97$ & contact threshold \\ \hline
ref. & language-model mask scores & $+0.67$ to $+0.97$ & contact threshold \\ \hline
ref. & language-model attention & $-0.97$ to $-0.87$ & contact threshold \\ \hline
\end{tabular}
\begin{flushleft}Sequence neighbours within two positions are excluded in every graph and
the edge count is matched to that of the contact graph; rung~0 is a trajectory and has
neither. The reference order contains one
tie, so exact agreement gives $+0.97$; exchanging Ala347 and Leu353, or Ile341 and
Ala347, gives $+0.87$, and when the computed arrival times contain no tie of their own the
thirty attainable values run from $-0.97$ to $+0.97$. For
rung~1, the correlations were $+0.87$ in six preparations, $+0.67$ in thirteen and $+0.56$
in one. For rung~3, four of the five grid points gave $+0.87$ and one gave $+0.97$. The
mask-based and attention-based networks are shown for comparison and are not part of the
ladder.
\end{flushleft}
\label{table2}
\end{table}

\begin{table}[!ht]
\centering
\caption{{\bf Effects of edge-weight shuffling, rewiring and protonation on arrival-order agreement.}}
\begin{tabular}{|l|l|l|l|}
\hline
\textbf{Manipulation} & \textbf{Graph} & \textbf{Before} & \textbf{After} \\ \thickhline
Edge weights shuffled & language-model Jacobian & $+0.87$ & $+0.84 \pm 0.08$ \\ \hline
Edge weights shuffled & force-field energy & $+0.67$ & $+0.72 \pm 0.12$ \\ \hline
Contact replaced by energy & structural contact & $+0.67$ & $+0.67$ to $+0.87$ \\ \hline
Source histidine protonated & force-field energy & $+0.87$ & $+0.87$ \\ \hline
Edges rewired, degrees kept & language-model Jacobian & $+0.87$ & $-0.05 \pm 0.47$ \\ \hline
\end{tabular}
\begin{flushleft}Shuffled, rewired and randomised entries are the mean and standard
deviation of 200 draws; the edge count is held fixed throughout. The two shuffled rows
give one-sided $p = 0.64$ and $p = 0.85$ against their own nulls and the rewired row
gives $p = 0.025$. For the histidine protonation experiment, hydrogen atoms were added
with OpenMM Modeller rather than PDBFixer, giving a different preparation of the
force-field network from the one used in the main analysis; the comparison there is
between the protonation states within that preparation. Of these manipulations, only the
one that changes which residues are connected produces a large reduction in agreement
with the published order.
\end{flushleft}
\label{table3}
\end{table}

\subsection*{The flow does not resolve into a single dominant pathway}

\begin{figure}[!h]
\figfile{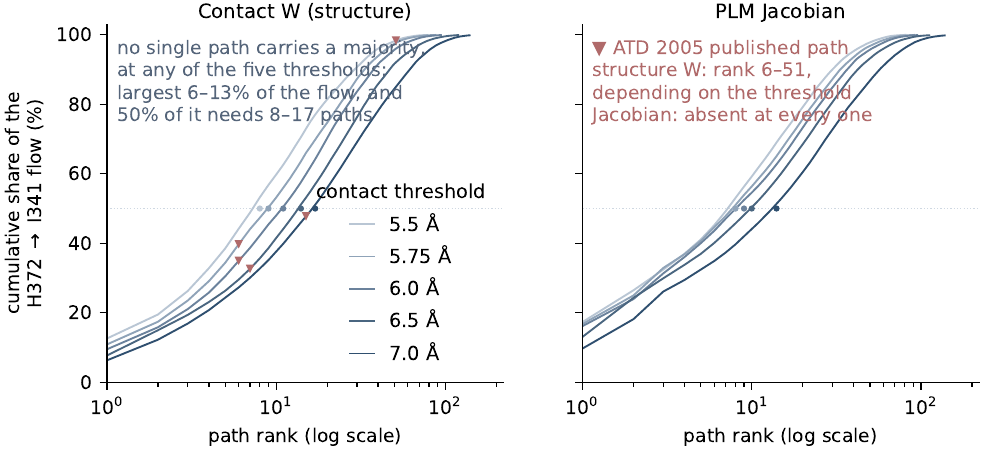}
\caption{{\bf The flow does not concentrate in one route.} Decomposition of the
stationary flow from His372 to Ile341 into individual source-to-sink routes, ordered by
the share each carries, for the contact graph and the language-model graph across the
contact-threshold grid. No route carries a majority in any case; the route published in
2005 is marked where it appears.}
\label{fig5}
\end{figure}

Before asking which residues the flow passes through, it is worth asking whether ``the
pathway'' is the right object. Decomposing the stationary flow from His372 to Ile341 into
individual source-to-sink routes gives no dominant one (Fig~\ref{fig5}). The most heavily
used single route carries between $6.3\%$ and $12.6\%$ of the total on the contact graph
and between $9.7\%$ and $17.4\%$ on the language-model graph, depending on the contact
threshold; in no case does any route carry a majority, and half of the flow requires
between $8$ and $17$ routes. The result also holds for the other four ATD
residues tested as sinks: repeating the decomposition with Ala347, Leu353, Phe325 and
Ile327 as the sink, over both graphs and the whole threshold grid, the largest single
route carries at most $31.3\%$, and that maximum occurs for Ile327, the residue nearest the
source at $8.2$~\AA{} (\nameref{S1_Appendix}). The route proposed in 2005 is not singled out either: on the
contact graph it ranks between $6$th and $51$st across the threshold grid, and on the
language-model graph it does not appear in the decomposition at all.

We note two things about how this is reported. The total number of routes is not a
property of the graph but of where one stops counting --- it runs from $149$ to $375$
depending on the cutoff applied to small contributions, while the share carried by the
largest route is stable to the first digit --- so we report shares and not counts.
Second, the absence of a route carrying a majority of the flow does not depend on the
decomposition procedure. In any non-negative decomposition, the flow assigned to a route
cannot exceed the smallest current on its edges. The upper bound on the flow carried by
any single route is therefore $B^{*} = \max_{p} \min_{e \in p} |F_e|$, where the maximum
is taken over all directed source-to-sink paths. The decomposition used here extracts a
path attaining this bound first. With unit injected current, $B^{*}$ is the maximum
possible fraction of the total flow that can be assigned to a single route. Across both
networks and the contact-threshold grid that fraction does not exceed $17.4\%$, and
across all five exits examined it remains below $32\%$. The flow assigned to individual
routes, and the reported number of routes needed to carry half the flow, do depend on the
procedure.

The measure that needs no decomposition is the participation ratio of the edge currents,
$P_{\mathrm{edge}} = (\sum_e |F_e|)^2 / \sum_e |F_e|^2$, the effective number of edges
carrying the flow: one if a single edge carried everything, $k$ if $k$ edges carried equal
amounts. On the contact graph it is $82$ to $114$ edges over the threshold grid, which is
$31\%$ to $40\%$ of the edges that carry any current at all, and the single busiest edge
carries $2.4\%$ to $3.1\%$ of the total edge-current mass $\sum_e |F_e|$. That
denominator is not the injected unit current: a unit of current crossing several edges in
series contributes to each of them, so edge-current shares and route shares are different
quantities and are not comparable with one another. On the language-model graph it is $56$ to $70$
edges, $19\%$ to $30\%$ of those carrying current, with a busiest edge of $3.6\%$ to
$4.5\%$. The position-only null gives values of $25\%$ to $28\%$, within the range of the
language-model graph but below that of the contact graph. A broadly distributed edge
current is therefore not unique to networks built from structural or language-model
information; but on none of the three is the flow carried by a handful of edges.

\begin{figure}[!h]
\figfile{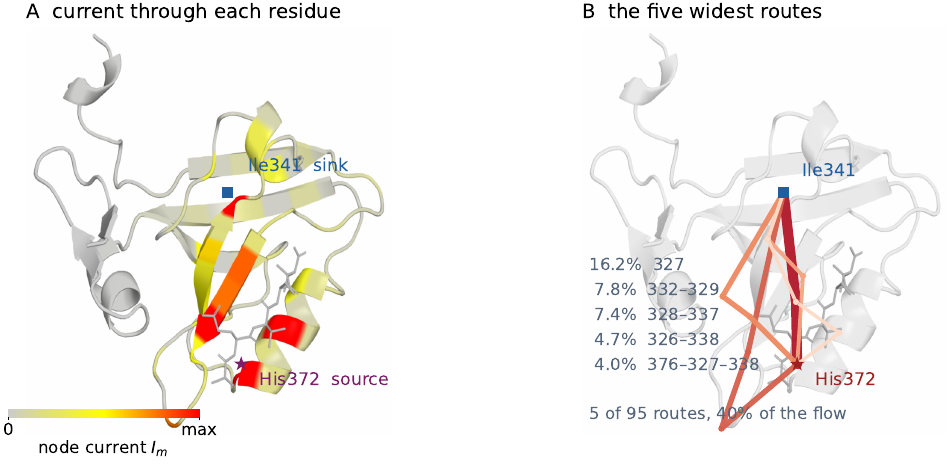}
\caption{{\bf The stationary flow, on the structure.} The same source and sink as
Fig~\ref{fig5}, in the view of Fig~\ref{fig1}. (A) Node current $I_m$ for each residue.
The source and the sink also carry the injected and extracted unit and are therefore not
on the same footing as the rest; the colour scale is set by the largest current away from
them. (B) The five widest routes, drawn through the side-chain centroids, with line width
proportional to the share each carries. Together they account for two fifths of the flow
and overlap within the same region of the domain. Route shares depend on the
extraction procedure (\nameref{S1_Appendix}). Both panels are the language-model graph at the
$6.0$~\AA{} threshold, at the edge count of the contact graph.}
\label{fig6}
\end{figure}

Neither result depends on the language model: both
are already true of the graph built from the crystal structure. Within these fixed
residue networks, and for the stationary flow computed on them, what the calculation
supports is a conducting region rather than a route. Placing the same decomposition on
the structure shows what that region is (Fig~\ref{fig6}): the widest routes are not
separate corridors but overlapping traversals of one densely connected part of the
domain, and the node currents are spread over that part rather than concentrated along
any of them.

\subsection*{Moving the source: three perturbation experiments}

In the stationary construction the perturbation site is an argument and not a part of the
model. The pseudoinverse belongs to the graph: once it has been formed for a fixed graph,
moving the source is one matrix--vector product. This matters
for comparison with experiment, because the experiments that have been done on this
domain do not all perturb the same place: energy was deposited on a buried histidine in
the original simulation, coupling free energies have been measured from that histidine
and, separately, from the bound ligand, and deep mutational scanning has been read with
the distal helix as the perturbed element --- a helix that makes no direct contact with the ligand,
yet whose removal lowers its affinity 21-fold~\cite{Petit_2009}.
The agreement with experiment can therefore be reported as a function of where the
perturbation is placed rather than for a single favourable choice. What follows is not a
controlled exchange of the source: the three comparisons differ in the graph the readout
is computed on and in the experiment it is scored against, as well as in the site
perturbed.

\begin{figure}[!h]
\figfile{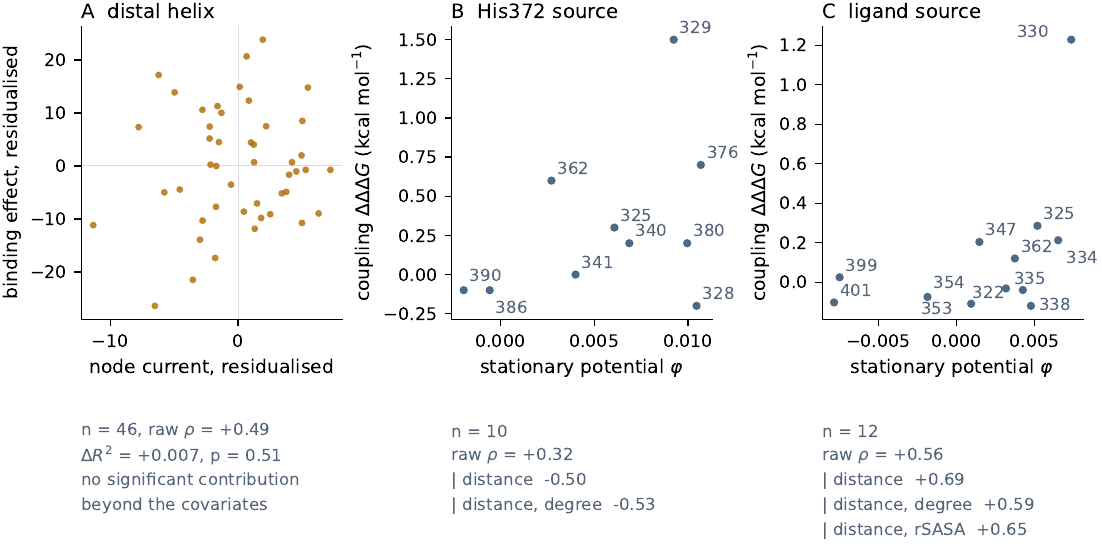}
\caption{{\bf The three experimental comparisons.} Three perturbation sites, three
experiments; the graph and the readout differ between them (Table~\ref{table5}).
(A) Distal helix as the source and the ligand-binding face as the sink, against
per-residue binding effects from deep mutational scanning, on the contact graph. Both
axes are shown after the four covariates of this axis --- distance from the source helix,
distance from the ligand, weighted degree and relative solvent accessibility --- have been
removed, which is the comparison the nested test makes. The measured quantity plotted is
the size of the change in binding on deletion of the helix; the raw rank correlation with it is
$+0.49$ at this threshold, and no contribution is detectable once the four are accounted
for.
(B) His372 as the source, the site the original simulation heated, against
double-mutant-cycle couplings measured from that histidine. The positive rank correlation becomes
negative after controlling for distance. (C) The residues contacting the ligand as the source, against
double-mutant-cycle couplings measured from the ligand. Here the correlation is retained
when covariates are added. Panels B and C are on the language-model graph, carry ten and
twelve residues, and are reported without $p$-values at those sizes. In panel C the
correlation controlling for distance together with solvent accessibility uses the ten of
those residues for which solvent accessibility is available.
The same axis placed on the structure is in the appendix
(\nameref{S1_Appendix}); the distal-helix axis of panel A is placed beside its covariates
in Fig~\ref{fig8}. All panels use the $6.0$~\AA{} contact threshold; the ranges
across the threshold grid are given in the text.}
\label{fig7}
\end{figure}

The three perturbation sites can be compared against the three experiments
(Table~\ref{table5}). Neither the graph nor the transport readout is the same in all
three: the distal-helix axis uses node current and the stationary potential on the
contact graph, whereas the two double-mutant-cycle axes take the stationary potential on
the language-model graph as their principal analysis. For the distal-helix axis, each
readout is evaluated for its additional contribution to explaining the magnitude of the
measured binding effects across $46$ residues, after four covariates are controlled:
distance from the source helix, distance from the ligand, weighted degree and relative
solvent accessibility. No language-model network enters that analysis. For the two
double-mutant-cycle axes, sample sizes of ten and twelve residues limit what a regression
can establish, and rank correlations are reported with at most two covariates partialled
out. Fig~\ref{fig7} shows the three comparisons.

\begin{figure}[!h]
\figfile{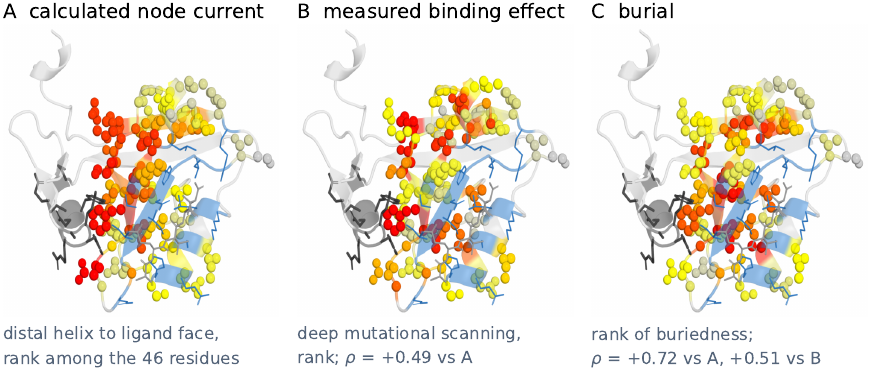}
\caption{{\bf Node current, measured effect and burial on the structure.} The $46$ measured
residues on the structure, in the view of Fig~\ref{fig1}, with the source helix in dark
sticks and the ligand-binding face in thin blue sticks. Each panel is coloured by rank
among those residues, since a current, a binding effect and a solvent accessibility are
not the same quantity and should not share a scale. (A) Node current from the distal helix
to the ligand-binding face on the contact graph. (B) The size of the measured dependence of the per-residue binding
effect on the distal helix (\texttt{dddg\_delC}). (C) Burial, as the rank of $1-$rSASA. The three maps pick out overlapping parts of
the domain, and the calculated current resembles burial more closely than it resembles the
measurement. Contact threshold $6.0$~\AA{}.}
\label{fig8}
\end{figure}

With the perturbation on the distal helix, the ligand-binding face as the sink and the
deep mutational scanning data as the readout, no contribution to the covariate model is
detectable. Over the
threshold grid the node current adds between $+0.000$ and $+0.012$ to the explained
variance and the stationary potential between $+0.000$ and $+0.026$, none of it
significant on $46$ residues. The raw correlation is much larger --- node current against
the magnitude of the measured per-residue effect is $+0.42$ to $+0.63$ --- and what
absorbs it is visible in the covariates themselves: at the adopted threshold, against
\texttt{ddg\_NpdzC}, distance from the ligand gives $-0.71$, weighted degree $+0.64$ and
relative solvent accessibility $-0.67$, while the node current gives $+0.62$. The current is itself strongly associated with burial
and packing, and placing the three quantities on the structure
makes that visible (Fig~\ref{fig8}): the calculated current, the measured effect
and burial pick out overlapping parts of the domain, and the calculated current resembles
burial ($\rho = +0.72$) more closely than it resembles the measured dependence on the
distal helix, \texttt{dddg\_delC}, which is the quantity shown in that figure ($+0.49$;
against \texttt{ddg\_NpdzC}, the first-order effect used earlier in this paragraph, it is
$+0.62$). An
earlier version of this analysis, with contacts defined between $\mathrm{C}\alpha$ atoms,
appeared to show a signal; it did not reproduce under the side-chain contact definition
used here, and it had not passed the declared criterion in the first place
(\nameref{S1_Appendix}).

With the perturbation on His372 --- the site the original simulation heated --- and the
double-mutant-cycle couplings measured from that same histidine as the readout, the raw
correlation is $+0.27$ to $+0.32$ for the language-model graph and $+0.56$ for the contact
graph. On the language-model graph the positive correlation does not hold up under
control for distance: it becomes negative, between $-0.50$ and $-0.61$, at every point of
the threshold grid. Distance alone correlates with the measured couplings at
$\rho = -0.56$, which is the conclusion the original measurement
reached~\cite{Chi_2008}, and our result points the same way.

With the perturbation on the ligand, the positive correlation is retained under covariate
control. The correlation between the stationary potential and the measured coupling free
energies~\cite{Laursen_2020} is $+0.45$ to $+0.56$ for the language-model graph at every
point of the threshold grid; it is $+0.43$ to $+0.73$ controlling distance, $+0.46$ to
$+0.66$ controlling distance and degree, and $+0.41$ to $+0.65$ controlling distance and
solvent accessibility. At the three smallest thresholds the correlation rises under
control and at the two largest it is unchanged to within the resolution of twelve
residues. Neither the sequence-separation baseline nor the attention-derived graph
reproduces this positive correlation.

Given the small sample sizes, the two double-mutant-cycle comparisons are descriptive,
and the three settings differ in graph and measurement as well as in source, so the
effect of moving the source is not isolated. The different patterns of agreement
nevertheless raise the hypothesis that the biological placement of the perturbation
matters when relating network propagation to functional allostery: the positive
correlation with the measured couplings is retained under covariate control when the
source is the ligand-binding face, and not when it is the buried residue the 2005
simulation chose. Whether the language-model graph provides information beyond structural
connectivity remains unresolved.

\begin{table}[!ht]
\centering
\caption{{\bf Three perturbation sites, three experimental comparisons.}}
\begin{tabular}{|l|l|l|l|l|l|}
\hline
\textbf{Source} & \textbf{Graph} & \textbf{Readout} & \textbf{Data} & \textbf{$n$} & \textbf{Controlled} \\ \thickhline
distal helix & contact & $I_m$, $\phi$ & DMS~\cite{Hidalgo_Carcedo_2026} & $46$ & no increment detected \\ \hline
His372 & language model & $\phi$ & DMC~\cite{Chi_2008} & $10$ & correlation negative \\ \hline
ligand face & language model & $\phi$ & DMC~\cite{Laursen_2020} & $12$ & correlation retained \\ \hline
\end{tabular}
\begin{flushleft}$I_m$ is the node current and $\phi$ the stationary potential; DMS is
deep mutational scanning of binding and DMC a double-mutant cycle for coupling; the
ligand face is the set of residues contacting the ligand. The first row is a nested test on
$46$ residues with four covariates controlled; the other two carry ten and twelve residues
and are descriptive rank correlations, reported without $p$-values at these sizes. The
last column states what the comparison gave once covariates were controlled, at every
point of the contact-threshold grid; the correlation retained on the third row is
positive. Because the graph, the readout and the
measurement all change between rows, the table reports the agreement obtained in each
setting and does not isolate the effect of moving the source.
\end{flushleft}
\label{table5}
\end{table}

\subsection*{A post-hoc comparison on the distal helix}

The three comparisons above place a language-model graph on two of the three perturbation
sites and a contact graph on the third. That asymmetry follows from how the analyses were
written rather than from a choice about what to test, and it is removed here by evaluating
all four graphs on the distal-helix axis, against the same scan, from the same source and
sink, with the same four covariates, at the same edge density and over the same threshold
grid (Table~\ref{tableposthoc}). The source is the nine residues of the helix, the sink the
seventeen of the ligand-binding face, and the evaluation set the $46$ measured residues that are
neither; every graph is thresholded to the edge count of the contact graph, $426$ at
$6.0$~\AA{}. The sequence-neighbour exclusion is carried by the language-model graphs and not by
the contact graph here, because applying it to the contact graph isolates Ala402, one of the nine
source residues, and the injection into that residue then has nowhere to go: the residual of
$L\phi = b$ rises from $3 \times 10^{-15}$ to $0.11$, approximately the one ninth of the
current placed there. That asymmetry does not produce the contact result. Applying the
exclusion and renormalising the injection over the source residues that retain edges ---
eight at the three narrower thresholds, all nine at the two wider ones, where the residue is
not isolated --- restores conservation, to a residual of $4 \times 10^{-15}$, and leaves the additional variance on the
helix-dependence term at $+0.001$ to $+0.010$ across the grid, every value at $p \ge 0.44$,
against $+0.001$ to $+0.005$ without the exclusion. The comparison was added after the frozen analyses were
complete and is reported as such: it is not held against the two declared criteria, the
five thresholds are not independent tests of one another, and across four graphs, two
readouts and two measured terms the grid contains eighty cells.

For the term that reports dependence on the helix, the stationary potential of the
substitution-response graph adds $+0.043$ to $+0.090$ of explained variance beyond the four
structural covariates, at nested $F$ $p$ of $0.105$, $0.040$, $0.017$, $0.018$ and $0.027$
across the grid, against $+0.001$ to $+0.005$ at $p$ from $0.60$ to $0.80$ for the contact
graph. Shuffling the weights of the substitution-response graph while keeping its edges leaves the contribution
in place at every threshold, with one-sided $p$ from $0.12$ to $0.41$. Rewiring it at
fixed degree, within the same admissible set of pairs the graph itself is built on,
substantially reduces the mean increment, with nominal one-sided $p$ below $0.05$ at four
of the five thresholds and a range of $0.005$ to $0.114$; these are the nominal values of
$200$ draws, uncorrected for multiple comparisons, and at $p$ near $0.03$ the draw-to-draw
variation is not negligible. In one draw of the two hundred at the narrowest threshold the
sources, sinks and evaluated residues did not all fall in one component; excluding that
draw moves the threshold's $p$ from $0.114$ to $0.115$. That is the ordering
the arrival order gave on five residues, obtained here on a different readout, against a
different measurement, over $46$ residues. The two are not independent replications: the
domain, the inferred matrix and the construction of the graph are shared, and what differs
is the readout, the quantity scored and the number of residues.

Two things keep this from being evidence that the inferred graph is the better
representation. The partial correlation is negative at every threshold, $-0.254$ to
$-0.368$, so residues the graph places closer to the helix depend on it less, which is not
the direction the construction would predict, and the relation between modelled transport
and a change in binding free energy is not one this work establishes. And although the estimated
contribution remains positive after controlling for the contact potential, with nominal
significance at four of the five thresholds --- in a model carrying both potentials and the
weighted degree of both graphs it adds $+0.052$ to $+0.092$ at $p$ from $0.017$ to $0.078$,
against $+0.000$ to $+0.016$ for the contact potential added last --- the difference between the two does not
separate from zero: a bootstrap over residues gives $95\%$ intervals that all contain it,
the widest being $[-0.052, +0.224]$. That bootstrap treats residues as exchangeable
sampling units and does not account for spatial or network dependence between them, so the
intervals are exploratory. On the second measured term the ordering is reversed, the
contact graph taking what little is there, $+0.026$ at a $p$ of $0.088$ at best, and the
substitution-response potential nothing. With only $46$ residues, power is limited,
particularly for small increments, so the absence of a detectable contribution here does
not establish its absence.

\begin{table}[!ht]
\caption{{\bf Four graphs on the distal-helix axis, added after the frozen analyses.}
Additional explained variance in each measured per-residue binding term beyond the four
structural covariates, for the stationary potential, as the range over the
contact-threshold grid; $p$ is the range from the nested $F$-test. The two null columns
give the nominal one-sided $p$ against $200$ draws, uncorrected for multiple comparisons,
and were computed for the substitution-response graph, the binary contact graph being
unchanged by weight shuffling; they are the nulls of the stationary potential, those of the
node current being recorded with the code. The weighted degree in the covariates is that of the graph
under test, recomputed for every randomised graph. For reference, the position-only graph,
built from sequence separation alone, gives $+0.000$ to $+0.002$ on \texttt{dddg\_delC} and
$+0.014$ to $+0.020$ on \texttt{ddg\_NpdzC}. The node-current readout and the full grid of
eighty cells are given in S2 Table.}
\footnotesize
\begin{tabular}{llrrrr}
\hline
Term & Graph & $\Delta R^2$ & $F$ $p$ & shuffle & rewire \\
\hline
\texttt{dddg\_delC} & substitution resp. & $+0.043$--$+0.090$ & $0.017$--$0.105$ & $0.12$--$0.41$ & $0.005$--$0.114$ \\
 & contact & $+0.001$--$+0.005$ & $0.60$--$0.80$ & --- & --- \\
 & mask-derived & $+0.007$--$+0.052$ & $0.076$--$0.53$ & --- & --- \\
 & attention & $+0.000$--$+0.001$ & $0.81$--$0.88$ & --- & --- \\
\texttt{ddg\_NpdzC} & substitution resp. & $+0.000$--$+0.002$ & $0.64$--$0.97$ & $0.50$--$0.97$ & $0.58$--$0.94$ \\
 & contact & $+0.000$--$+0.026$ & $0.088$--$0.98$ & --- & --- \\
 & mask-derived & $+0.007$--$+0.017$ & $0.17$--$0.38$ & --- & --- \\
 & attention & $+0.005$--$+0.015$ & $0.20$--$0.46$ & --- & --- \\
\hline
\end{tabular}
\normalsize
\label{tableposthoc}
\end{table}

\subsection*{Limits, measured}

We have quantified several limitations of this framework. We consider three types of
limitations: those of the readout, those of a static graph as a model of allostery, and
those of the inferred weights (Table~\ref{table4}).

\subsubsection*{The readout}

The comparison with the published ATD arrival order uses only five residues. With one tied
pair in the reference order and no ties in the predicted order, only $30$ distinct Spearman
correlations are possible. Exact agreement gives $+0.97$, whereas reversing the arrival
order of Ala347 and Leu353 gives $+0.87$ (Table~\ref{table4}). Given this limited
resolution, we do not interpret small differences in correlation as evidence that one
network performs better than another. The readout is also sensitive to small changes in the
edge weights. Repeated preparations of the same structure differ only in where hydrogens are
placed. In a set of five preparations, the absolute pairwise interaction energies before
density matching agree with those of the first at rank correlations of $+0.975$ to
$+0.987$. Across twenty preparations, agreement with the published arrival order ranges
from $+0.56$ to $+0.87$. A point estimate
from this readout would be misleading, and it is reported as a range throughout.

We do not base our conclusions on a single contact threshold. We attempted to select one
using an independent domain, the SH3 domain of GRB2, and the same regression against
binding free energies measured by deep mutational scanning~\cite{Faure_2022}. Across the
thresholds at which the contact graph is connected, the increment in explained variance
ranged from $+0.000$ to $+0.014$, with no statistically significant increment. The
regression therefore provided no clear basis for selecting a threshold.

We instead examined the sensitivity of the results to the contact threshold. Rung~2 meets
the declared criterion at some thresholds but not at others (Fig~\ref{fig3}). Results
identifying individual residues that are not consistent across neighbouring thresholds are
treated as exploratory. These results show that the choice of contact threshold can affect
the conclusions of the network analysis.

The hyperparameters used to construct the weight matrix from the language-model Jacobian
were fixed at their initial values without a hyperparameter search. They were not optimised
against the results reported here, and we make no claim that these settings are optimal.
All transport analyses used the 300M-parameter model. The larger model was used only to
assess contact accuracy, so the sensitivity of the transport results to model size remains
untested.

\subsubsection*{Comparison with two established methods}

We compared the language-model conduit score with scores from two established approaches to
allosteric communication. The regression uses the $46$ residues with measured binding
effects and controls six covariates: distance from the ligand-binding face, distance from
the ligand, language-model sequence entropy, the measured change in folding free energy,
weighted degree and relative solvent accessibility. The conduit score is computed from the
ligand-binding face to a uniform sink. This regression is the one on which the declared
criteria are evaluated. The two comparison scores enter directly as per-residue predictors,
using the same regression framework.

The first is Ohm~\cite{Wang_2020}, which infers allosteric communication from a structure
by percolation. We used the per-residue scores deposited for this domain, which cover all
$46$ measured residues. The second is a coevolutionary coupling model, fitted by the
pseudo-likelihood inference underlying EVcouplings~\cite{Hopf_2018} to a Pfam alignment of
$30{,}000$ sequences. Its per-residue score is the sum of the five strongest couplings at
sequence separations of five or more, following a rule specified before the comparison was
run, and it covers $45$ of the $46$ residues. Ohm requires structural information, whereas
the coevolutionary model uses only sequence information.

The statistical power of this comparison is limited. Depending on the variance already
explained by the six baseline covariates, an increment in explained variance of
approximately $0.05$ to $0.08$ is required for eighty per cent power at the five per cent
level. Smaller increments can still be detected, but with lower power. The comparison
therefore does not separate a score that carries no information beyond the covariates from
one whose independent contribution is too small to be resolved at this sample size.

Neither score shows a statistically significant contribution beyond the six covariates.
The raw rank correlations are $+0.14$ with the change in binding free energy of the
truncated construct and $+0.24$ with the free energy of the first binding step for Ohm,
and $+0.33$ and $+0.35$ with the same two quantities for the coevolutionary score; these
do not depend on the contact threshold used here, which enters neither score. After
controlling for the covariates, the increments in explained variance across the
contact-threshold grid are $+0.001$ to $+0.004$ ($p = 0.60$ to $0.80$) for Ohm and below
$+0.001$ ($p = 0.86$ to $1.00$) for the coevolutionary score (\nameref{S1_Appendix}).

Both scores are themselves correlated with several of the covariates. The Ohm score
correlates with relative solvent accessibility at $-0.50$, with the measured change in
folding free energy at $+0.38$, and with weighted degree at $+0.34$ to $+0.40$. The
coevolutionary score correlates with language-model sequence entropy at $-0.39$, with
weighted degree at $+0.32$ to $+0.37$, and with relative solvent accessibility at $-0.35$.
Only the correlations with weighted degree vary with the contact threshold, which is the
only covariate computed from the thresholded graph. Adding either score as a seventh
covariate leaves the increment attributable to the conduit score almost unchanged. By
convention, Ohm assigns zero scores to its source residues, which include His372, the
residue heated in the 2005 ATD simulation.

None of the three scores shows a statistically significant contribution beyond the six
covariates under the regression conditions examined here. The lack of a significant
contribution is therefore not unique to the language-model score. These results do not
establish that the three methods perform equally well, or that any one of them is superior
to the others.

\subsubsection*{A static graph}

A further limitation is that propagation is computed on a fixed graph. A perturbation can
change the conformational ensemble of a protein. The calculations reported here use a fixed
weight matrix and do not explicitly model conformational rearrangements or changes in the
populations of conformational states. The response of PDZ3 to a photoswitched perturbation
has been interpreted as a redistribution over a rugged free-energy
landscape~\cite{Bozovic_2020}, and the elementary step of its allosteric transition has
been described as a concerted rearrangement of a cluster of contacts~\cite{Ali_2022}.

The six inter-residue contacts reported to form during the allosteric
transition~\cite{Ali_2022} are far apart in the crystal structure. Measured between
side-chain heavy atoms, as contacts are defined in this work, the six pairs are separated
by $6.3$ to $15.2$~\AA{}. Five of the six therefore lie beyond every threshold of the
grid, and the remaining pair, residues $328$ and $401$, is an edge of the contact graph at
the two largest thresholds and not at the three smallest. The language-model graphs are not
built from distances, and at the adopted threshold two of the six pairs, both of them
within the distal helix, are edges of them: residues $397$ and $402$ in all
three, and residues $394$ and $402$ in the mask-based matrix. The framework models propagation on a fixed network and
does not describe the formation or loss of contacts during the transition, the
redistribution among conformational states, or the sign of the resulting change in binding
affinity.

ATD follows the redistribution of kinetic energy, whereas the quantities computed here
describe transport on a weighted graph. Neither directly measures the coupling free energy
obtained from a double-mutant cycle. The rank correlations reported above do not establish
a quantitative relationship between transport and thermodynamic coupling.

The diffusion time has no calibrated physical scale, since a uniform rescaling of the
Laplacian is equivalent to a rescaling of time. The diffusion times reported here therefore
cannot be compared with time constants obtained from experiments or from molecular
dynamics.

\subsubsection*{The inferred weights}

Agreement with the published arrival order remained broadly similar under the reweightings
we examined: shuffling the weights, replacing them with force-field interaction energies,
and changing the protonation state of the heated residue. Individual shuffled draws do move
the order, but the distribution stays centred close to the observed value. This is robustness against those particular
reweightings and not invariance under every possible assignment of weights, and it concerns
the arrival order rather than every readout computed here. If what a weight matrix
contributes is mostly its edge set, the performance of a language-model graph would track
the quality of its inferred contact map.

That is a hypothesis, and this work does not test it. Testing it would mean separating
the accuracy of the inferred contacts from everything else a weight matrix carries ---
which residues are joined, how the degrees are distributed, whether the graph stays
connected, what diffusion it supports --- and a comparison that matches one of those
quantities does not hold the others fixed. Whether a network derived from sequence
carries information about propagation beyond structural connectivity is therefore left
open here.

The accuracy of the inferred contact map can be stated without that comparison, since it
is a property of the matrix itself. Short-range pairs are over-predicted, with precision
$0.34$ at separations of three to five residues, where $92$ of $140$ edges are not
contacts. The longest-range contacts are mostly missed, with recall $0.19$ at separations
of $48$ or more. Sequence separation is not the same as spatial distance, so these strata
do not correspond directly to allosteric distance.

Finally, all of the above concerns one small domain of $115$ residues with an allosteric
separation of about $20$~\AA{}. Whether the balance between topology and weights is the
same in a larger protein, where a perturbation must cross a longer distance and the
network is less uniformly connected, is not answered here.

\begin{table}[!ht]
\centering
\caption{{\bf Limits, and the evidence or status of each.}\\ For the non-deterministic
preparation, $\rho$ is the correlation with the published arrival order across twenty
repeated preparations of the same structure. In a separate set of five, the absolute pairwise
interaction energies before density matching agree with those of the first at rank
correlations of $0.975$ to $0.987$. The swap in the first row is Ala347 for Leu353; the tie in the
reference order makes the first exchange free and a different swap costs more.}
\begin{tabular}{|l|l|l|}
\hline
\textbf{Kind} & \textbf{Limit} & \textbf{Evidence or status} \\ \thickhline
readout & comparison uses five residues & exact $+0.97$; one swap $+0.87$ \\ \hline
readout & preparation non-deterministic & $\rho$ $+0.56$ to $+0.87$ \\ \hline
readout & contact threshold not fixed & reported across a declared grid \\ \hline
readout & configuration not optimised & initial values; no search run \\ \hline
static graph & contact formation and loss & not modelled on a fixed graph \\ \hline
static graph & transport, not free-energy coupling & relation not established \\ \hline
static graph & no calibration to physical time & no physical timescale \\ \hline
weights & may track contact accuracy & hypothesis; not tested here \\ \hline
weights & dependence on model size & $300$M only; untested \\ \hline
weights & one domain, $115$ residues, $20$~\AA{} & not answered \\ \hline
\end{tabular}
\label{table4}
\end{table}

\section*{Discussion}

\subsection*{Distributed conduction through residue networks}

Allosteric communication in this domain may be better described as distributed conduction
through a residue network than as transmission along a single dominant pathway. This is a
statement about where modelled current goes, and not about where function is sensitive.
The flow between a perturbation site and a distant functional site spreads over a
connected region. Across both networks, the contact-threshold grid and the five exits
examined, no single route can carry more than $32\%$ of the total flow, whichever
non-negative decomposition is used. Within the decomposition used here, which does depend on the
procedure, the route proposed for this domain two decades ago is not among the widest.

The ordering in which the five reference residues are reached depends, across the
constructions examined here, more on which residues are connected than on how strongly the
model says they interact. The order is largely preserved when the weights are shuffled on a
fixed edge set, when the network is built from force-field interaction energies instead, and
when the protonation state of the heated residue is changed. That the modelled weights make
little difference to this readout is not a statement that interaction energies are
unimportant in the protein.

The original ATD study examined the propagation of a perturbation using non-equilibrium
molecular dynamics. The graph formulation used here describes transient diffusion and
stationary flow within the same mathematical framework. This allows networks constructed
from different sources of information to be compared, and the roles of connectivity and of
interaction weights to be examined separately.

The sensitivity of the arrival order to connectivity has implications for the
interpretation of residue-level scores. When propagation depends largely on which residues
are connected, two methods may assign high scores to the same residues because their
networks share similar connections. Agreement between their scores therefore does not
necessarily provide independent evidence about the protein. The arrival order of the five
reference residues illustrates the importance of the particular pattern of connections: it
is largely preserved under weight shuffling, but is less well reproduced by the
degree-preserving rewiring and by the sequence-separation control examined here.

Different methods applied to PDZ domains implicate different sets of residues, which
together cover more than half of the amino acids of the domain~\cite{Gautier_2018}. That
review leaves open whether the discrepancies reflect limitations of the different methods
or a complexity particular to this family. The stationary flow found here is distributed
over a connected region rather than concentrated along a single dominant route. Different
methods may therefore identify different parts of a broader conducting region. We did not
test this possibility: the methods compared in that review were not run here.

Molecular dynamics simulations of PDZ3 have described the allosteric transition as a
concerted rearrangement of a cluster of contacts rather than as a sequence of steps along a
chain~\cite{Ali_2022}. Simulations of PDZ domains have also attributed the coupling to
several competing mechanical pathways mediated by rigid secondary
structures~\cite{Dorbath_2026}. These findings are compatible with a distributed
description of allosteric communication. The static network used here, however, describes
neither the conformational changes seen in those simulations nor their evolution in real
time; Dorbath et al. note the latter as a limitation of network models. Agreement with the
arrival order reported by ATD therefore does not establish the underlying physical
mechanism, or imply that it is sequential.

The comparison with the arrival order reported by ATD uses only five residues. With so few
residues, the rank correlation takes discrete values, limiting its ability to distinguish
between networks. The analysis of stationary flow, by contrast, examines
the distribution of conduction across the entire network.

\subsection*{Residue networks inferred from protein sequences}

A residue network whose weights are inferred from sequence information alone reproduced
much of the arrival order reported by ATD for the five reference residues. Structure prediction also removes
the need for an experimentally determined structure of the protein under study. Widely used
structure prediction models are, however, trained on experimentally determined structures,
whereas the language model used here was trained on sequences alone.

After accounting for the six covariates, we detected no statistically significant
contribution from the language-model conduit score to explaining the binding free energy
changes measured by deep mutational scanning. The same was true of an established
structure-based method and of a coevolutionary model. Failing to detect a contribution is
not the same as its absence.

A comparison added after those analyses were complete, on a different axis, points the same
question in the other direction. With the distal helix as the source and the stationary
potential as the readout, the substitution-response network leaves a contribution to one of
two measured binding terms that four structural covariates do not account for, and that
survives controlling for the contact potential. Three things keep that from settling
anything: the partial correlation runs opposite to what the construction predicts, the
difference between the two networks does not separate from zero, and the ordering reverses
on the second measured term. The comparison was not pre-specified, and its thresholds are
not independent of one another.

Whether the network inferred from sequence carries allosteric
information beyond structural connectivity therefore remains an open question. Answering it would
require separating the accuracy of the inferred contacts from everything else the matrix
carries.

Many applications of protein language models to allostery identify allosteric sites or
pockets~\cite{Gatlin_2026}. The framework here addresses a different question, about how a
perturbation propagates between specified residues. The two are complementary rather than
competing.

\subsection*{Biological interpretation of network propagation}

The three perturbation settings examined here showed different degrees of agreement with
the experimental measurements. After controlling for distance, the positive correlation
obtained with the language-model network for the His372 source reversed, whereas a positive
correlation remained for the ligand-contacting source. For the distal-helix source, no
statistically significant contribution beyond the four structural covariates was detected
on the contact network; the exploratory comparison described above found one for the
substitution-response network, in the direction of less dependence on the helix. Because the graph and the experiment differ between these settings as well,
these comparisons do not isolate the effect of moving the source. Heating one buried side
chain is a physical probe of energy transport, whereas ligand binding across an interface
is a biological perturbation, and the two need not rank residues alike. When the question
concerns a biological perturbation, the source should represent that perturbation.

Distributed conduction does not necessarily imply distributed functional sensitivity. The
readouts used here do not identify the residues that control functional coupling. Whether
functional sensitivity is as distributed as the conduction remains an open question.

\subsection*{From propagation to functional allostery}

The framework describes propagation through a fixed residue network; it does not describe
changes in conformation or in the populations of conformational states. The contacts within this domain that are reported to mediate the
conformational transition~\cite{Ali_2022} are for the most part not edges of the networks
examined here. Nor do the results
establish that propagation and the conformational response are separable in time.

Three aspects of allosteric communication should therefore be kept separate. Conduction
through a residue network can be distributed rather than concentrated along a single
dominant pathway. The source should represent the biological perturbation under study.
Understanding functional allostery requires connecting this propagation to the changes in
conformation, in the populations of conformational states and in function that an
allosteric effect consists of. Establishing that connection remains an open problem.

\section*{Materials and methods}

\subsection*{System and numbering}

All calculations use the third PDZ domain of rat PSD-95 in the peptide-bound crystal
structure 1BE9~\cite{Doyle_1996}, chain A, comprising $115$ residues numbered $301$ to
$415$. Two numbering conventions appear in the literature for this domain and differ by
four positions: the original ATD study numbers within the domain, with an offset of $296$
relative to the full-length protein, so that the heated residue His76 of that work is
His372 here and the published arrival order
Ile327, Phe325 $\rightarrow$ Ile341 $\rightarrow$ Ala347 $\rightarrow$ Leu353 follows; the
infrared and non-equilibrium simulation literature on this domain uses an offset of
$300$. The assignment was checked against structure rather than assumed, by mapping
reported contacts onto 1BE9 at each candidate offset and taking the offset that places
them in contact.

\subsection*{Graph weights}

\paragraph*{Structural contact.} An edge is placed between two residues when the minimum
distance between their side-chain heavy atoms is below a cutoff, and the weight is
binary. Glycine, which has no side-chain heavy atom, is represented by its
$\mathrm{C}\alpha$. Side chains rather than $\mathrm{C}\alpha$ atoms are used because the physics
being reformulated is side-chain physics: the original simulation heated a side chain,
and the published route runs through side-chain packing. The difference is not cosmetic;
the pair Phe337--Phe400, for example, is $3.61$~\AA{} apart by side-chain heavy atom and
$9.39$~\AA{} by $\mathrm{C}\alpha$, so a $\mathrm{C}\alpha$ graph systematically loses
long side-chain contacts. Weights are binary because the readout was shown to be
insensitive to weight magnitude, which makes a decay constant an unused parameter rather
than a fitted one.

The cutoff is reported as a declared sensitivity axis over
$5.50$, $5.75$, $6.00$, $6.50$ and $7.00$~\AA{}. Values below $5.50$~\AA{} were excluded
in advance by a connectivity requirement: at $5.00$~\AA{} the graph splits, separating six
residues of the $\alpha_2$ helix and its flanks (371, 373, 374, 377, 380 and 381) from the
largest component. The value $5.75$~\AA{} is retained in the grid
because it was the argmax of the independent selection procedure described below, which
did not discriminate. Figures that must show a single graph use $6.00$~\AA{}; this is a
display choice and not a selection. Statistical statements computed on a contact graph are
reported over the whole grid; the exceptions, stated where they occur, are the comparisons
specific to one preparation of the force-field network.

\paragraph*{Force-field interaction energy.} Hydrogens and missing heavy atoms were added
with PDBFixer 1.12.0 at pH 7.0, with no missing residues built. Interaction energies were
computed with OpenMM 8.6.1 and the Amber14 ff14SB force field~\cite{Maier_2015,Eastman_2017}
with no cutoff, by extracting charges, Lennard-Jones parameters and the exception list
from the \texttt{NonbondedForce} object and summing atom pairs within each residue pair,
with 1--2 and 1--3 pairs excluded and 1--4 pairs scaled as the force field specifies. The
weight is the absolute value of the summed energy, so a strongly repulsive pair becomes
as conductive an edge as an equally strong attractive one. The magnitude of a pairwise
interaction energy is used here as a graph weight and not as a physically derived thermal
conductance; the rung tests whether a weighting built from the force field changes the
readout, not whether the graph transports energy as the molecule does. Electrostatic, van der Waals and total
variants were built separately; a distance-dependent dielectric $\epsilon(r) = 4r$ is
primary, with $\epsilon = 1$ and $\epsilon = 78$ as declared sensitivity. Covalent
neighbours are set to zero, since a non-bonded sum is not meaningful there, and for the
comparison between rungs the same two-position exclusion as the other graphs is applied.
Retaining pairs two positions apart raises the ratio of the largest weight to the median
from about $5$ to $32$ on the strength of a single pair, which is why the rungs are
compared under the common exclusion. Because
hydrogen placement is not deterministic, the sensitivity of the arrival order to it was
assessed over twenty preparations and is reported as the resulting range; weight-shuffled
nulls are on record for five of them. The protonation state of His372 was varied
explicitly by switching hydrogen addition to OpenMM's \texttt{Modeller} with specified
variants. The heavy-atom coordinates were held fixed across the three
calculations, while the protonation state of His372 was varied explicitly. Hydrogen addition is not
deterministic on that shared structure either, so the three networks were stored after
preparation and the values reported are read from them. The comparison between the
electrostatic term, the van der Waals term and their total was made the same way, as a
separate preparation of its own: the heavy-atom stage is run once, the three protonation
states share it, and the electrostatic, van der Waals and total matrices are stored with
the hashes of the heavy-atom and hydrogen coordinates. The figures quoted for the three
terms are read from those stored matrices, so that the text and the recorded output cannot
diverge as the preparation is repeated.

\paragraph*{Language model.} Residue-pair scores were taken from ESM Cambrian
(300M parameters)~\cite{ESMC_2024} as a categorical Jacobian~\cite{Zhang_2024}. Each position $i$ is
substituted with each of the twenty amino acids $a$ in turn, and the change in the
model's output logits at every other position $j$ and amino acid $b$ is recorded,
giving $J_{iajb} = \ell_{jb}(x_{i \to a}) - \ell_{jb}(x)$; this requires of order
$20L$ forward passes for a sequence of length $L$. The wild-type sequence is placed in
the same batch as the variants it is subtracted from, so that batch-dependent numerical
differences cancel. The quantity recorded is a difference of logits, not of normalised
probabilities, and not a change in hidden representation.

The tensor is reduced to a weight matrix in four steps. Each $20 \times 20$ block is
doubly centred over $a$ and $b$, which removes the component that shifts the whole
distribution at $j$ and keeps the part that depends on the pair of amino acids. Each
block is then contracted to one number by its Frobenius norm and symmetrised,
$C_{ij} = \tfrac{1}{2}(\lVert \tilde{J}_{i \cdot j \cdot} \rVert_F + \lVert \tilde{J}_{j
\cdot i \cdot} \rVert_F)$; a norm is used because the Laplacian requires non-negative
weights, and the asymmetry that is discarded is where the model departs from a pairwise
description. Average product correction is applied to $C$, with the near-diagonal band
that will be discarded excluded from the background estimate, so that bonded neighbours
cannot depress the corrected values of distant pairs. Negative entries are then set to
zero and the result raised to the power $p$. The configuration governing these steps was
frozen before any analysis and never searched: correction applied, $p = 1.0$,
symmetrised, sequence neighbours within two positions set to zero, backbone weight zero.

Two further sequence-derived matrices were built for comparison: a mask-based matrix,
from the cosine change in the final-layer representation when each position is masked,
and an attention-based matrix, from the model's attention averaged over heads and layers.
No alignment, structure or trajectory is used at inference for any of the three.

\paragraph*{Density matching.} Because a denser graph conducts differently, every weight
matrix is thresholded to the edge count of the contact graph under the same conditions
before any readout is computed. All comparisons between rungs are therefore at matched
density. The substitution-response scores, and the ranking of residue pairs they give, are
obtained from sequence alone; structural information enters this comparison only through
the target edge count the graphs are matched to, which is a choice made so that no rung can
win by being denser than another rather than a step in constructing the
substitution-response graph. The sequence-neighbour exclusion is built into the language-model graphs by the
frozen configuration, and is applied to the contact and force-field graphs as well
wherever they are compared with those --- the arrival order, the null models and the
figures --- so that the comparison is not between graphs with different near-diagonal
content. In the regressions against experiment the contact graph is used as built, retaining
sequence-neighbour contacts; none of the covariates is a function of sequence separation,
so proximity along the chain is not controlled for in those regressions. The sensitivity
of the distal-helix comparison to this choice is examined separately below.

\subsection*{Transport on the graph}

A protein is represented as a weighted undirected graph on its $N$ residues, in which the
nonnegative weight $W_{ij}$ specifies the effective coupling between residues $i$ and $j$;
none of the readouts depends on where those weights come from. With $D$ the diagonal
matrix of weighted degrees $D_{ii} = \sum_j W_{ij}$, the graph Laplacian is $L = D - W$,
and the modelled spread of a perturbation obeys $\dot{T} = -LT$, so that a perturbation
localised on residue $s$ evolves as
\begin{equation}
T(t) = e^{-tL} e_s ,
\label{eq:kernel}
\end{equation}
with $e_s$ the unit vector on the source. This is a graph analogue of the energy
redistribution ATD follows in a simulation, not a calculation of the molecular dynamics
response itself.

To complement the transient, the stationary response to a sustained source--sink
perturbation is also calculated. This is a second readout of the same network, for
comparison with experimental coupling measurements, and not an assertion that the network
current represents a free-energy flux or that a mutation establishes a current. For a
balanced injection $b$ adding a unit current at a source and removing it at a sink, the
response integrated over all time is
\begin{equation}
\phi \;=\; \int_0^{\infty} e^{-tL}\,b \;\mathrm{d}t \;=\; L^{+} b ,
\label{eq:pinv}
\end{equation}
with $L^{+}$ the Moore--Penrose pseudoinverse. The integral converges when $b$ sums to
zero within every connected component of the graph; when it does not, the identity holds
with $b$ replaced by its projection $LL^{+}b$ onto the range of $L$, which is what the
pseudoinverse returns. The consequence for the injections used here is set out below. Eq~\eqref{eq:pinv} is a potential on the
residues, from which the flow along each contact follows by Ohm's law,
\begin{equation}
F_{ij} \;=\; W_{ij}\,(\phi_i - \phi_j) ,
\label{eq:ohm}
\end{equation}
for a resistor network whose conductances are the edge weights. The injection holds the
network away from equilibrium rather than letting it relax to the uniform state a closed
network approaches. Eqs~\eqref{eq:kernel}--\eqref{eq:ohm} are defined properties of a
weighted graph: whether they correspond to the flow of energy, of free energy or of
nothing physical at all is a property of the weights and not of the mathematics, and is
the subject of the comparisons reported above.

\subsection*{Readouts}

The heat kernel $e^{-tL}$ was evaluated by eigendecomposition of $L$. Arrival time is the
first time at which the component at a residue reaches $0.003$, evaluated on a logarithmic
grid of $4000$ points in $\lambda_2 t$ between $10^{-4}$ and $10^{2}$; the readout is
unchanged over thresholds from $0.0005$ to $0.005$ (\nameref{S1_Appendix}). For a unit pulse in a closed system the
long-time limit is $1/|C_s|$ inside the connected component $C_s$ that holds the source and
zero outside it, which at $6.0$~\AA{} is $0.0089$ on the contact graph ($|C_s| = 112$) and
$0.0105$ on the language-model graph ($|C_s| = 95$); the adopted $0.003$ lies below that
limit on every graph examined, since only residues whose response transiently overshoots a
higher value ever reach it. Thresholds of $0.01$ and $0.03$ were examined and rejected
because on the contact graph fewer than three of the five residues are then reached and no
order remains to correlate. Time is expressed as $\lambda_2 t$ with
$\lambda_2$ the smallest nonzero eigenvalue, so that the time axis is invariant to an
overall scaling of the weights: a uniform rescaling $L \to cL$ with $c > 0$ changes every
arrival time by the common factor $1/c$ and leaves the ordering and the pairwise ratios
unchanged, whereas changing individual edge weights does not have that property and can
reorder the arrivals. Here $\lambda_2$ is positive on a connected graph, which is why connectivity constrains
the contact thresholds considered below. The constraint was imposed on the contact graph
itself; after the sequence-neighbour exclusion is applied a few residues at the termini
and in loops are left with no edges --- three at $6.0$~\AA{} (Asp332, Ala402, Ser408) and
at $5.5$~\AA{} six isolated residues and one further two-residue component,
and eight to twelve on the language-model graph depending on the threshold, almost all of
them in the C-terminal tail --- so each graph used has one large connected component and,
depending on the threshold, isolated residues or a smaller component beside it. Accordingly
$\lambda_2$ is in general the smallest nonzero eigenvalue rather than the
algebraic connectivity, and arrival time is undefined for a residue outside the
component containing the source. The uniform injection is well defined in this setting
and needs no special handling: since the pseudoinverse removes the mean within each
component, $L^{+}(e_s - \mathbf{1}/N)$ restricted to the component $C$ containing the
source equals the field obtained by solving $C$ alone with $b = e_s - \mathbf{1}/|C|$,
and vanishes outside $C$ (verified numerically, agreement to $2 \times 10^{-15}$). The
uniform sink is therefore uniform over the source's component rather than over the
protein, which also means that the comparison across thresholds and across graphs is
between different components. We checked that this does not affect what is reported:
in every graph, at every threshold, each evaluated residue of each of the six
comparisons lies in the same component as that comparison's source, and the
C-terminal residues that the language-model graph isolates carry no experimental
measurement and are in no evaluation set. Such residues are omitted from the arrival-order
correlation, which is computed over the five named residues. For every graph for which a
five-residue arrival-order correlation is reported, all five lie in the connected component
containing the source. In the electrostatic controls, failures of this condition are
reported as limitations of connectivity and no correlation is assigned.

The stationary quantities follow from $L^{+}$ as in
Eqs~\eqref{eq:pinv}--\eqref{eq:ohm}. Two injections are used. The two-terminal form
$b = e_S/|S| - e_K/|K|$ places the sink on a named residue or set, and the uniform form
$b = e_S/|S| - \mathbf{1}/N$ removes the current evenly over the domain where no single
residue is the natural sink; both sum to zero, which is what the construction requires.
When the graph is connected, that is also what makes Eq~\eqref{eq:pinv} converge, since
$b$ then has no component along the constant null vector of $L$. The graphs used here are
not always connected, and a global zero sum is then not sufficient: the integral converges
only if the injection balances within each connected component separately, which the
uniform form does not do. What the pseudoinverse returns in that case is the solution for
the injection projected off the null space, component by component. For the uniform sink
this is the same as removing the current evenly within the component that contains the
source, and leaving the other components untouched: residues outside it receive no
current and carry none. We verified this equivalence numerically: the potential obtained
from the global uniform injection $b = e_S/|S| - \mathbf{1}/N$ agrees, to machine
precision ($10^{-17}$), with the potential obtained by solving the source's component
alone under $b = e_S/|S| - \mathbf{1}/|C|$, where $C$ is that component. The two
quantities compared are therefore both uniform-sink potentials, not a uniform-sink and a
two-terminal potential, which in general differ. The two-terminal injection is unaffected, since source
and sink always lie in the same component. The effective resistance between the two sites is
$R(s,k) = b^{\mathsf{T}} L^{+} b$, a measure of network transmission and not a rate. The source--sink
conditions used in these comparisons are listed in Table~\ref{table6}: the heated histidine for the arrival order, the ligand-binding face
against a uniform sink for the regression against deep mutational scanning, the distal
helix against that face for the perturbation axis of the same experiment, and His372
against Ile341 for the flow decomposition and the effective resistance, with the two
double-mutant-cycle axes placing the source on His372 and on the ligand-contacting
residues respectively, both against a uniform sink. Node current is evaluated at every residue but compared only away from the
source and the sink, where it would otherwise count the injected unit. Routes were
enumerated from the edge flows as follows. Directing each edge from higher to lower
potential makes the positive flows acyclic, since $\phi$ decreases from source to sink
along every edge that carries current. On that acyclic graph the widest source-to-sink
route --- the one whose narrowest edge is largest --- is found by dynamic programming in
order of decreasing potential, its bottleneck flow is recorded as the route's share and
subtracted from the residual capacity of each of its edges, and the step is repeated until
the widest remaining route falls below $10^{-4}$ of the total outflow from the source.
Where the source or the sink is a set of residues, current also flows within the set;
that part is not carried out of the set and is excluded from the total, which is the net
current leaving the source set. Shares are expressed relative to that net injected current, which the cutoff leaves
accounted for to $99.8$\% or more. The decomposition of a flow into routes is not unique:
this greedy peeling is one procedure among several that reproduce the same edge flows, so
an individual route's share is a property of the procedure as well as of the graph.
Shares are therefore reported with the procedure stated, and counts, which depend on the
cutoff, are not. The largest share is an exception. Because current flows downhill in
potential, the edges carrying it form a directed acyclic graph, and the widest route in
it --- the one maximising the smallest current on any of its edges,
$B^{*} = \max_{p} \min_{e \in p} |F_e|$ --- is obtained exactly by dynamic programming
over the residues in order of decreasing potential. In any decomposition into
non-negative source-to-sink flows a route's flow cannot exceed the current on any of its
edges, and so cannot exceed $B^{*}$; the greedy procedure extracts a route attaining it
first, so the largest share reported here equals that bound. Other non-negative
decompositions may assign smaller shares to individual routes, but none can exceed it. It was
checked against an independent calculation of $B^{*}$ by bisection on the edge currents,
agreeing in all fifty combinations of graph, exit and contact threshold.

A measure of concentration that does not use the decomposition is the participation ratio
of the undirected edge currents, $P_{\mathrm{edge}} = (\sum_e |F_e|)^2 / \sum_e |F_e|^2$,
computed over the edges carrying a current above $10^{-12}$ of the largest. It is reported
beside the count of those edges, since it is sensitive to the density of the graph and to
the length of the routes rather than to their number alone, and beside the position-only
null at matched density for the same reason.

The node current at residue $m$ is $I_m = \tfrac{1}{2}\sum_j |F_{mj}|$, the absolute values
being necessary because the signed flows cancel at every residue that conserves current.
The conduit score subtracts from a residue's share of that current the share it carries
irrespective of where the perturbation is placed. The reference field is the node current
averaged over all $N$ single-residue sources against a uniform sink,
$\bar{I}_m = \frac{1}{N}\sum_{s=1}^{N} I_m^{(s)}$, and the score is
\begin{equation}
c_m \;=\; \frac{I_m}{\sum_{u} I_u} \;-\; \frac{\bar{I}_m}{\sum_{u} \bar{I}_u} ,
\label{eq:conduit}
\end{equation}
both sums running over all $N$ residues, so that $\sum_m c_m = 0$. The currents are
averaged first and the average is normalised afterwards, which is not the same as
normalising each source and then averaging. Weighted degree does not enter
Eq~\eqref{eq:conduit}; it is a separate covariate.

\paragraph*{Relation to the Gaussian network model.} $L^{+}$ on a contact graph is the
object the Gaussian network model already uses: with uniform weights, $L$ is the Kirchhoff
matrix whose pseudoinverse gives equilibrium fluctuations and their
correlations~\cite{Haliloglu_1997}. What differs here is the question put to it ---
transport between two designated sites, rather than the fluctuation of each residue at
equilibrium --- and no claim of novelty is made for the matrix itself. The relation between
transport on a residue network and those equilibrium fluctuations has itself been established:
treating propagation as a Markov process on the network, the hitting and commute times of that
process can be written in terms of the same Kirchhoff matrix, and the commute time between two
residues is proportional to the mean-square fluctuation in the distance between them~\cite{Chennubhotla_2007}. The two are not the
same physical object even where the matrix is: a fluctuation at equilibrium is not a flow,
and Eq~\eqref{eq:pinv} describes a state held away from equilibrium by injection at one
site and removal at another.

\begin{table}[!ht]
\centering
\caption{{\bf Boundary conditions for each comparison.}}
\begin{tabular}{|l|l|l|l|}
\hline
\textbf{Comparison} & \textbf{Source} & \textbf{Sink} & \textbf{Readout} \\ \thickhline
arrival order & His372 & --- (closed) & arrival time \\ \hline
flow decomposition & His372 & Ile341 & route shares \\ \hline
deep mutational scanning & ligand face ($<5.0$~\AA) & uniform & conduit score \\ \hline
distal-helix axis & $\alpha_3$ (394--402) & ligand face & node current, $\phi$ \\ \hline
His372 axis~\cite{Chi_2008} & His372 & uniform & $\phi$ \\ \hline
ligand axis~\cite{Laursen_2020} & ligand contacts of P$-2$ & uniform & $\phi$ \\ \hline
\end{tabular}
\begin{flushleft}The closed-system diffusion of Eq~\eqref{eq:kernel} has no sink; the
stationary readouts use the two-terminal or the uniform injection as listed. The distal
helix is the perturbed element of the deep mutational scanning experiment and is used as a
source in its own right; the regression evaluated under the declared criteria places the
source on the ligand-binding face.
\end{flushleft}
\label{table6}
\end{table}

\subsection*{Regression analysis}

Each regression compares two nested models of the same measured quantity. The measured
per-residue effect is the dependent variable, and the covariates form the base model. The
score under test is added to form the full model. All variables --- the measured effect,
the covariates and the score --- are converted to ranks before fitting, ties taking the
average rank. The additional explanatory contribution is reported as
$\Delta R^2 = R^2_{\mathrm{full}} - R^2_{\mathrm{base}}$, and its significance is
evaluated with a nested $F$-test on $1$ and $n-p$ degrees of freedom, where $n$ is the
number of residues and $p$ the number of fitted parameters in the full model, including
the intercept.
The difference between the contributions of two graphs is not a nested comparison, and is
assessed instead by resampling residues with replacement, $2000$ times, the same residues drawn
for both graphs within a draw, recomputing each graph's additional explained variance on the
resampled set and taking the difference of the two; the interval reported is the $2.5$th to
$97.5$th percentile of those differences. The resampling treats residues as exchangeable
sampling units and does not account for the spatial or network dependence between them, so the
intervals are exploratory.

Where a partial correlation is reported beside such a test it is the Pearson correlation
between the residuals of the score and of the measured effect after both have been
regressed on the ranked covariates, this being the definition for which
$F = (n-p)\,r^2/(1-r^2)$ and $\Delta R^2 = r^2\,(1 - R^2_{\mathrm{base}})$ hold exactly. A
Spearman correlation between the same residuals is a different quantity and does not
satisfy those identities. The double-mutant-cycle comparisons are not accompanied by such
a test, and the partial correlations reported for them are Spearman correlations between
the residuals left after regressing the ranked variables on the ranked covariates.

Two regressions are used, with different sources, readouts and covariate sets. The
distal-helix analysis evaluates node current and the stationary potential on the contact
graph, for which the source is the $\alpha$3 helix, residues $394$ to $402$, and the sink
the ligand-binding face, the residues whose side-chain heavy atoms lie within $5.0$~\AA{}
of the ligand. Four covariates are controlled: distance from the source helix, distance
from the ligand, weighted degree and relative solvent accessibility. All four are
properties of the structure. The evaluation set is the $46$ measured residues that are
neither source nor sink. The two measured quantities are the per-residue binding terms of
the scan, \texttt{dddg\_delC} and \texttt{ddg\_NpdzC}; for each residue the mean of the
absolute values over the substitutions measured there is used, so the quantity is the size
of the effect and not its sign.

The second regression evaluates the conduit score and the two published residue scores
against the same measured residues and the same two quantities. The conduit score is
computed beforehand, with the source on the ligand-binding face and a uniform sink. Six
covariates are controlled: distance from the source face, distance from the ligand, the
sequence entropy of the language model's residue distribution, the folding free energy
change measured in the folding assay of the same deep mutational scan, weighted degree,
and relative solvent accessibility. The degree column is the weighted degree of the matrix
being scored, so the base model is not numerically identical from one row to the next;
where a published score is evaluated on its own, the degree of the contact graph is used.
Per-residue values from Ohm and from the coevolutionary model carry no source or sink of
their own and enter this regression directly as predictors. Each is also added to the six
covariates, and the conduit score is then tested over that seven-covariate model, so that
the question asked is whether the conduit score retains an increment once the published
score is already controlled. The coevolutionary model covers $45$ of the $46$ residues.

\subsection*{Null models and controls}

Four graph nulls are used. Three are random
and are drawn $200$ times each: shuffling edge weights while keeping the edge set;
rewiring the edges by double-edge swaps, $(i,j),(k,l) \rightarrow (i,l),(k,j)$, twenty
times per edge, which preserves the number of edges at every residue, the total edge count
and the multiset of weights exactly and changes only which pairs are joined; and keeping the number of edges while
randomising which pairs they join. Swaps that would create a self-loop, a duplicate edge
or a pair the sequence-separation exclusion forbids are rejected, so the null is confined
to the edge set the observed graph is itself permitted. One null is deterministic: it
collapses the weight matrix to a function of sequence separation alone, by averaging
weights within each separation and assigning that average to every pair at that
separation. Every null is matched to the same edge count as the graph it is compared
with, by keeping its strongest edges; where weights tie at the cutoff every tied edge is
kept, so a null whose weights take few distinct values can carry more edges than its
target. This matters only for the position-only null, which at the adopted threshold
carries $333$ edges on each of the three language-model graphs and $268$ on the
force-field graph, against a target of $267$. Shuffling edge weights is degenerate for a binary graph and is not reported there.

An earlier strength-product null, $W_{ij} = s_i s_j / \sum_k s_k$ built from the weighted
degrees $s_i$, was replaced by the rewiring null and is reported only in the supporting
record. The dense product graph does reproduce the original weighted degrees, to a rank
correlation of $0.999$, but matching its edge count keeps only the largest degree
products: that retains $17\%$ of the total strength, leaves about $70$ residues with none
at all, fragments the graph into $26$ to $78$ components and can leave the source isolated.
A failure to reproduce the arrival order could then not be separated from a failure to
conduct at all. The rewiring null answers the same question --- whether the number of edges at each
residue alone carries the order --- while leaving the graph as connected as the original. On the
substitution-response graph all five reference residues were reached in every rewiring draw
at every contact threshold; on the mask-derived graph between six and eight of the two
hundred draws fell short at the three narrowest thresholds and are excluded. The swap preserves the number of edges at each residue but not its weighted degree,
because the weights move with the edges. A variant that additionally
restores each residue's weighted degree after rewiring, by iterative proportional scaling
of the surviving edges, gives the same answer and is not reported separately.

Empirical one-sided $p$-values against a random null are computed as
$p = (1 + \#\{\rho_{\mathrm{null}} \ge \rho_{\mathrm{obs}}\}) / (1 + R)$ from 200 draws,
counting a draw that equals the observed value as exceeding it, which is the conservative
choice of the two. Draws in which the arrival order could not be computed, because
matching the density left the source isolated, are excluded from both the count and from
$R$; this occurred only for the edge-count-only null, in one to three of its 200 draws
depending on the graph, and in none of the rewiring draws. A draw in which the front
reached fewer than all five reference residues is excluded on the same grounds, so that
every correlation entering a null distribution is computed on the same five residues. The
code that produced the stored draws computed a correlation whenever at least three were
reached, and the distributions were first reported under that rule; restricting them to the
five-residue draws leaves the weight-shuffled and rewiring nulls on the language-model
graph unchanged at $0.64$ and $0.025$, changes the edge-count-only null on that graph from
$0.055$ to $0.047$, and changes the remaining nulls of Fig~\ref{fig4} by less than $0.006$.
On the threshold grid of the rewiring null the restriction leaves the substitution-response,
attention and contact graphs unchanged at all five thresholds, and moves the mask-derived
graph by up to $0.015$, from $0.020$ to $0.005$ at the narrowest. The earlier rule is
recorded here because the restriction was made after the distributions had been seen. The convention matters
here, and more than it usually would, because the statistic is a rank correlation over
five residues with one tie in the reference and, when the computed arrival times are
distinct, therefore takes only thirty
attainable values. The nulls pile up on a few of them. In the 200 weight-shuffled
draws on the language-model graph at the adopted threshold the null took four distinct
values, $97$ of them landing exactly on the observed $+0.87$ and $30$ above it, so the
convention used here gives $p = 0.64$ while counting strict exceedances alone would give
$0.15$. On the attention graph all $200$ draws equalled the observed value and none
exceeded it, so strict counting would report $p = 0.005$ for a null that never once beat
the graph itself. Mean and standard deviation are reported for
comparability with the rest of the literature but should not be used to reconstruct these
$p$-values, since the distributions are discrete and far from normal.

Statistical power for the increment in explained variance was estimated from the
non-central $F$ distribution for a nested regression with six baseline covariates and one
additional predictor, with numerator and denominator degrees of freedom $1$ and $N-8$. At a
significance level of $0.05$, the effect size required for eighty per cent power follows the
fixed-effects convention $\lambda = N f^{2}$, and the corresponding increment is
$\Delta R^{2} = f^{2}(1-R^{2}_{\mathrm{base}})/(1+f^{2})$, where $R^{2}_{\mathrm{base}}$ is
the variance explained by the covariates alone. For $N = 46$ this gives $f^{2} = 0.180$, and
for the coevolutionary model, which covers $45$ residues, $f^{2} = 0.184$. The baseline
models of the six-covariate regressions explain between about $0.50$ and $0.68$ of the
variance, which places the increment needed for eighty per cent power between $0.05$ and
$0.08$ for those. The four-covariate regressions on the distal-helix axis have a lower
baseline, about $0.33$ on the helix-dependence term, and correspondingly need a larger
increment, about $0.10$. These figures rest on the assumptions of the regression model,
including independence between residues, and the increment needed for a given power is not
a threshold below which nothing can be seen.

Two criteria were declared in advance for cases with sufficient power: a transport
readout passes only if a nested $F$-test against the covariate model, a one-sided test
against the weight-shuffled null, and a nested test including the position-only null as
an additional covariate are all significant at $0.05$; and a naming criterion requiring
the residues ranked highest after residualisation to recover independently identified
functional positions more often than chance, than the empirical null, and than the
position-only null. The double-mutant-cycle comparisons in this work involve ten and
twelve residues and cannot support a six-covariate model, so they are reported as rank
correlations without $p$-values and are not evaluated under these criteria.

\subsection*{Experimental data}

Coupling free energies from double-mutant cycles were taken from the published tables of
two studies, one perturbing His372~\cite{Chi_2008} and one perturbing the bound
ligand~\cite{Laursen_2020}; the first was transcribed from the publisher's typeset
article and checked cell by cell against it. These couplings are used as published, with
their sign, and so are compared on a different footing from the deep mutational scan, where
each residue carries the size of the effect rather than its direction. Per-residue binding effects from deep
mutational scanning were taken from the published data for this
domain~\cite{Hidalgo_Carcedo_2026}. The reported posterior probabilities of the first
study are probabilities that the coupling exceeds zero and are not $p$-values; no analysis
here uses them in place of one. Where that study reports more than one substitution at the
same position, the main analysis uses the variant with the highest reported probability
and a sensitivity check uses the mean over variants; this arises for Ala376, whose two
substitutions give $+0.7$ and $-0.2$~kcal~mol$^{-1}$, so the main analysis uses $+0.7$ and
the check $+0.25$.

\subsection*{Two established methods}

Per-residue values from Ohm~\cite{Wang_2020} for this domain were taken from the
deposited output accompanying~\cite{Faure_2022} and used without recomputation, so that
no choice of ours in running it can affect the comparison. The method sets its own thirteen
source residues to zero. None of these residues is included in the evaluation set. The
coevolutionary model was fitted with the same pseudo-likelihood inference that underlies
EVcouplings~\cite{Hopf_2018}, at its default regularisation, on the Pfam full alignment
of this family in focus mode on the PDZ3 sequence, with $30{,}000$ sequences drawn at
random from the alignment; a fit to $10{,}000$ sequences agrees with it at rank
correlation $+0.70$ to $+0.95$. The alignment covers the domain boundaries only, which
costs one of the forty-six evaluated residues. The per-residue scalar --- the sum of the
five strongest couplings at sequence separations of five or more --- was declared before
the comparison was run.

\subsection*{Contact-map accuracy}

The precision and recall quoted for the language-model graph treat the side-chain contacts
of the crystal structure as the truth, score the thresholded weight matrix at matched
density against them, and are computed within strata of sequence separation, since both
the number of pairs and the difficulty differ by orders of magnitude between short and
long separations.

\subsection*{What was frozen, and what was not}

The configuration above, the source and sink definitions, the null models and the two
criteria were frozen and are not adjusted in response to results; the frozen
configuration carries a hash recorded with the code. One comparison,
the four graphs on the distal-helix axis, was added after these analyses were complete; it
is reported as exploratory, is not held against either criterion, and introduced no change
to the configuration, the boundary conditions or the nulls. Three things are deliberately not
frozen and are reported as such. The contact threshold is a declared grid, because an
attempt to select it on the SH3 domain of GRB2 using the same regression against binding free
energies measured there~\cite{Faure_2022} returned explained variances of $+0.000$ to $+0.014$ with no
significant value, so its argmax would have been noise; that domain is consequently not
used for testing elsewhere. The configuration was never searched, so no selection entered
it and no optimality is claimed. And the readouts are not narrowed to one, since they
answer different questions; the pass criteria are fixed to the conduit score, so the
choice of readout cannot change an outcome.

\subsection*{Use of AI tools}

The author conceived and designed the study, selected the perturbation sites, the transport
readouts, the null models and the evaluation criteria declared in advance, and led the
development of the computational methodology and the preparation of the manuscript.

The author used three AI assistants --- Claude Code (Anthropic), Codex (OpenAI) and ChatGPT
(OpenAI) --- to support the implementation and revision of the analysis code, the drafting
and editing of the manuscript, the critical examination of scientific claims, the
verification of numerical results against the recorded outputs of the analysis scripts, and
checks for internal consistency.

The author directed the analyses, evaluated the AI-generated outputs, and made all final
scientific and editorial decisions. All numerical results generated in this study were traced to the
output of a script in the accompanying repository, and the analyses behind the main results
were re-run and verified against those outputs. The author takes full responsibility for the scientific
content and integrity of the work.

\subsection*{Code and data availability}

All code, the frozen configuration, and the force-field weight matrix reported here are
available without restriction under the MIT licence at
\url{https://github.com/nobusama/allosteric-network-transport}, with documentation and
tests. The release used for the calculations of the first version of this manuscript is
archived at doi:10.5281/zenodo.25439033. The cumulative release that adds the post-hoc
comparison on the distal-helix axis, the eighty cells of S2 Table, the stored force-field
component matrices, and the associated analysis records --- the frozen null draws of
Fig~\ref{fig4}, the arrival times and orders from twenty independent hydrogen placements,
and the threshold grid of the rewiring null --- is archived at doi:10.5281/zenodo.25670131;
doi:10.5281/zenodo.25439032 resolves to the most recent release. The experimental data are third-party depositions published under their own
terms and are not redistributed with the code; the repository records the source of each,
the command used to retrieve it, and the residue numbering each analysis reads.

\section*{Supporting information}

\paragraph*{S1 Appendix.}
\label{S1_Appendix}
{\bf Derivation of the transport quantities.} The diffusion equation on a weighted graph; the
short-time expansion and the sense in which an edge-weight score is its leading term; the
source--sink potential, its equivalence with the time-integrated response, and Ohm's law for the
edge currents; and the definitions of node current, effective resistance, the conduit score, and
the decomposition of flow into routes.

\paragraph*{S2 Table.}
\label{S2_Table}
{\bf Every cell of the post-hoc comparison on the distal-helix axis.} Comma-separated values,
eighty rows: four graphs by two readouts, the stationary potential and the node current, by two
measured binding terms, by the five contact thresholds. Each row carries the raw rank
correlation, the explained variance of the covariates alone, the additional explained variance
of the score, the $F$ statistic, the $p$ value of the nested test and the number of residues.
The table is reported in full so that the values quoted in the text can be read against the
cells that were not quoted.

\section*{Acknowledgments}

I thank David A. Agard for our earlier collaboration on anisotropic thermal diffusion.

\nolinenumbers

\bibliography{refs}

\end{document}